\documentclass[12pt,english]{article}
\usepackage[T1]{fontenc}
\usepackage[utf8]{inputenc}
\usepackage[dvipsnames]{xcolor}
\usepackage{amsfonts,amsmath,amssymb,amsthm,babel,fullpage,setspace,graphicx}
\usepackage{natbib,enumitem,booktabs,tabularx,array,lmodern,microtype}
\usepackage[multiple]{footmisc}
\usepackage{hyperref}
\definecolor{Redish}{HTML}{890F0F}
\hypersetup{colorlinks=true,linkcolor=Redish,citecolor=Redish,urlcolor=Redish,
  pdftitle={A Note on Robust Full-Surplus Extraction with Non-Expected-Utility Buyers}}
\newtheorem{theorem}{Theorem}
\newtheorem{proposition}{Proposition}
\newtheorem{lemma}{Lemma}

\theoremstyle{definition}
\newtheorem{definition}{Definition}
\newtheorem{example}{Example}
\newtheorem{assumptioninner}{Assumption}
\newenvironment{assumption}[2][]{%
  \renewcommand{\theassumptioninner}{#2}%
  \begin{assumptioninner}[#1]}{\end{assumptioninner}}
\newcommand{\E}{\mathbb E}

\newcommand{\supp}{\operatorname{supp}}
\newcommand{\Var}{\operatorname{Var}}
\newcommand{\Uset}{\mathbb U}
\begin{document}

\title{A Note on Robust Full-Surplus Extraction with Non-Expected-Utility Buyers}
\author{Mengxi Zhang%
\thanks{Department of Economics, University of Bonn, mzhang@uni-bonn.de.}
\and Mu Zhang%
\thanks{Department of Economics, University of Michigan, muzhang@umich.edu.}}
\date{\today}

\maketitle

\begin{abstract}
We characterize robust full-surplus extraction from a
non-expected-utility buyer using full-insurance mechanisms.
The key property is first-order risk aversion near the
outside option. Our result is robust to unknown risk and information
preferences and extends to environments with
context-dependent risk preferences.
We also illustrate the possibility of full-surplus
extraction under narrow bracketing.
\end{abstract}

\section{Introduction}
In earlier work, \citet*{AhnZhangZhang2025} show that, in a monopoly-pricing setting, a seller can achieve full-surplus extraction using a dynamic full-insurance mechanism when the buyer's preferences exhibit constant risk aversion (CRA), as studied by \citet{SafraSegal1998}, and are strictly risk-averse. Remarkably, this result holds even when the seller does not know the buyer's exact risk and information preferences. This raises a natural question: what properties of the buyer's preferences are essential for robust full-surplus extraction?

In this note, we show that robust full-surplus extraction extends well beyond the CRA class. The key property is \textbf{first-order risk aversion}: the risk premium for a small risk remains a positive fraction of its stakes even as the stakes approach zero. This property is shared by many familiar non-EU preference models, as illustrated in Section~\ref{sec:RF example}. Rather than imposing a global restriction on risk preferences, we require a common first-order effect across the buyer's possible risk preferences at some positive utility levels arbitrarily close to the outside option. Under our dominance and regularity assumptions, we show that this property is both necessary
and sufficient for robust full-surplus extraction using  full-insurance mechanisms. In particular, for every $\varepsilon>0$, a single mechanism can bring expected revenue within $\varepsilon$ of the full-information benchmark without requiring knowledge of the buyer's risk preference, information preference, or type distribution. The underlying intuition is that full insurance eliminates risk under truthful reporting, while misreporting can expose the buyer to risk. First-order risk aversion allows even arbitrarily small risks to provide effective reporting incentives.

We also explore the robustness of our result to several extensions of the preference environment. In particular, the buyer's risk preferences need not remain fixed throughout the mechanism: they may vary with the buyer's type, decision history, or the framing of the mechanism, in ways unknown to the seller. Moreover, the buyer need not even have well-defined or stable preferences over genuinely multistage risks. It suffices that the buyer's preferences over risks resolved in a single stage satisfy our maintained conditions at each decision history. Thus, full consequentialism is not essential for robust full-surplus extraction.

Finally, we provide an example showing that full-surplus extraction remains possible when the buyer exhibits narrow bracketing and expectation-based loss aversion with news utility. Whether the seller can achieve full-surplus extraction robustly without knowing whether the buyer uses narrow or broad bracketing remains an open question.

Another closely related paper is by \citet{RiveraStrack2025}, who also establish full-surplus-extraction results for non-EU agents using dynamic stochastic mechanisms. The main distinction between the two papers concerns the treatment of risk and information preferences. Their analysis maintains a fixed risk preference for each type and assumes reduction of compound lotteries in the evaluation of multistage risks. Our approach allows risk preferences to vary across decision histories and frames, without requiring stable or even well-defined preferences over genuinely multistage risks. Another distinction is that their analysis relies on mixture aversion, whereas ours relies on local first-order risk aversion. Neither condition implies the other, as discussed in
Section~\ref{sec:RF example}.


\section{The Model}\label{section_model}

A risk-neutral seller owns an indivisible object and values it at zero.
A buyer has privately known type $\theta\in\Theta=[0,1]$, drawn from a
distribution $\mathcal{F}$ with density $f>0$ almost everywhere on
$(0,1)$.  To better illustrate the robustness of our full-surplus-extraction result, we
distinguish three components of the buyer's preferences: utility over
deterministic outcomes, risk preferences, and information preferences.
We introduce each component in turn, and then specify what the seller
knows about the buyer.

\subsection{Deterministic utility}\label{sec:outcomes}

In this context, a deterministic outcome is $s=(\alpha,\tau)$, where
$\alpha\in\{0,1\}$ indicates allocation and
$\tau\in[-\bar\tau,\bar\tau]$ is the transfer from the buyer to the seller.
The outcome space is $S=\{0,1\}\times[-\bar\tau,\bar\tau]$.\footnote{The transfer bounds ensure that the buyer's utility is well defined and bounded from below. They can be chosen arbitrarily large and therefore impose no economically meaningful restriction.} 

The buyer evaluates deterministic outcomes through the index
$u(\theta,\alpha,\tau)$. Winning utility $u(\theta,1,\tau)$ is continuously
differentiable in $(\theta,\tau)$, strictly decreasing in $\tau$, and satisfies
\begin{equation}\label{eq:primitive_type}
 u_\theta(\theta,1,\tau)\geq m>0
 \qquad\text{on }\Theta\times[-\bar\tau,\bar\tau].
\end{equation}
Losing utility is type-independent:
\begin{equation}\label{eq:u0}
 u(\theta,0,\tau)=u_0(\tau),
 \qquad u_0(0)=0,
\end{equation}
where $u_0$ is continuously differentiable and strictly decreasing. We assume that, holding the transfer fixed, winning is always weakly preferred to losing, and that the transfer cap is sufficiently large:
\begin{equation}\label{eq:dominance_cap}
 u(\theta,1,\tau)\geq u_0(\tau),
 \qquad u(1,1,\bar\tau)<0.
\end{equation}
These conditions imply that willingness to pay $w(\theta)$, defined by
$u(\theta,1,w(\theta))=0$, exists uniquely in $[0,\bar\tau)$, is continuous,
and is positive for $\theta>0$. The full-information revenue benchmark is
\[
 R^*:=\int_0^1 w(\theta)\,d\mathcal{F}(\theta).
\]
It represents the buyer's expected willingness to pay when receiving
the object for certain. By \emph{full-surplus extraction}, we mean that the
seller can achieve expected revenue arbitrarily close to this benchmark.

Two inverse-payment functions will be useful. Whenever feasible, let
\begin{equation}\label{eq:inverse}
 u(\theta,1,T(\theta,v))=v,
 \qquad T_0(v):=u_0^{-1}(v).
\end{equation}
Here, $T(\theta,v)$ is the transfer that gives type $\theta$ utility-index
value $v$ when receiving the object, while $T_0(v)$ is the transfer
that delivers the same utility-index value without receiving the object. Both are defined for every
$v\in[0,\bar v]$, where $\bar v:=u_0(-\bar\tau)>0$.
They are continuous, $T(\theta,0)=w(\theta)$, and $T_0(0)=0$.
As $v\downarrow0$, $T(\theta,v)\to w(\theta)$ uniformly in $\theta$ and
$T_0(v)\to0$. 

We first define the lottery spaces used to describe the buyer's risk and information preferences. For a compact metric space $X$, let $\mathcal L(X)$ be the Borel
probability measures on $X$, endowed with weak convergence. Set
$\mathcal L^0(X)=X$, $\mathcal L^1(X)=\mathcal L(X)$, and
$\mathcal L^K(X)=\mathcal L(\mathcal L^{K-1}(X))$.
The domain $\Gamma(X)=\bigcup_{K\geq0}\mathcal L^K(X)$ contains all
finite-depth compound lotteries. Write $l$ for a one-stage lottery,
$\gamma$ for a compound lottery, $\bar\gamma$ for its reduced terminal
distribution, and $\delta_x$ for certainty of $x$. Any lottery with fewer than $K$ stages can be treated as a $K$-stage lottery by adding degenerate draws after all uncertainty has been resolved.

Let $Z=[\underline z,\overline z]$ be a compact interval containing the
range of $u$. Applying $u(\theta,\cdot,\cdot)$ to the terminal outcomes of
$\gamma\in\Gamma(S)$ induces a compound lottery
$\gamma_\theta\in\Gamma(Z)$ over utility-index values. In the baseline model, the buyer cares only about this induced
compound lottery. Thus, two compound lotteries over outcomes
that induce the same compound lottery over utility-index values are equivalent. 
At the end of the note, we briefly discuss an example of {narrow
bracketing}, in which the buyer evaluates allocation and payment
separately,  rather than combining them into a single utility index as in our baseline model.

\subsection{Risk preference}\label{sect:risk}

The buyer's \emph{risk preference} describes how the buyer evaluates
one-stage lotteries over utility-index values. It is represented by a
continuous certainty-equivalent functional
$U:\mathcal L(Z)\to Z$, normalized by $U(\delta_z)=z$. In the baseline model, we assume that risk preferences are
type-independent. We later show that our full-surplus-extraction
result extends to type-dependent risk preferences.

We first impose two basic dominance assumptions on $U$.
We assume that $U$ respects \emph{strict first-order stochastic
dominance} (strict FOSD): if $l$ FOSD-dominates $l'$ and the two
distributions differ, then $U(l)>U(l')$.
We also assume that $U$ respects \emph{second-order stochastic
dominance} (SOSD): if $l$ dominates $l'$ in the increasing-concave
order, then $U(l)\geq U(l')$.\footnote{We discuss relaxing SOSD to weak risk aversion,
which requires only $U(l)\leq\E_l[z]$ for every lottery $l$,
at the end of Section~\ref{subsec:FSE}.} In particular,
\begin{equation}\label{eq:weakRA}
 \min\supp(l)\leq U(l)\leq \E_l[z].
\end{equation}
Here, $\min\supp(l)$ denotes the smallest value in the support of $l$.

We next introduce two additional assumptions on the buyer's attitude toward small risks, which will play a central role in our robust full-surplus-extraction result.
Consider a binary lottery that yields utility-index values $z-h$ and
$z+h$, each with probability $1/2$, where $z>0$, $h>0$, and
$z-h,z+h\in Z$. Define its normalized risk premium as
\begin{equation}\label{eq:kh}
 k_h(z):=\frac{z-U(\tfrac12\delta_{z-h}+\tfrac12\delta_{z+h})}{h}.
\end{equation}
The maintained dominance assumptions imply $0\leq k_h(z)\leq1$.
Whenever the limit exists, define
\[
k(z):=\lim_{h\downarrow0}k_h(z).
\]
We introduce the following two assumptions on $U$.

\begin{assumption}[Regularity for a fixed $U$]{R$_U$}\label{ass:R}
There exists $\rho>0$, with $[0,\rho]\subset Z$, such that
$k(z)$ exists for every $z\in(0,\rho)$ and is continuous on
$(0,\rho)$. Moreover, for every compact interval
$J\subset(0,\rho)$,
\[
 \lim_{\varepsilon\downarrow0}
 \sup_{\substack{z\in J\\0<h\leq\varepsilon}}
 |k_h(z)-k(z)|=0.
\]
\end{assumption}

\begin{assumption}[First-order risk aversion for a fixed $U$]{F$_U$}\label{ass:F}
For every $\varepsilon>0$, there exists $z\in(0,\varepsilon)$
at which $k(z)$ exists and $k(z)>0$.
\end{assumption}

\subsubsection{Discussion and examples}\label{sec:RF example}

\paragraph{Interpretation and motivation.}
Assumption~\ref{ass:R} is primarily a technical regularity condition on the local risk premium. It requires that, as the size of a symmetric binary risk approaches zero, the normalized risk premium converges to a continuous function $k(z)$, locally uniformly in the certain payoff level $z$. Importantly, it places no restriction on whether the limiting coefficient is strictly positive.  

In contrast, Assumption~\ref{ass:F} is a substantive restriction on the buyer's attitude toward small risks. When $k(z)>0$, the risk premium for a small symmetric binary risk remains a positive fraction of the stakes even as the stakes approach zero. This property is known as \emph{first-order risk aversion}. By contrast, under twice-differentiable expected utility with strictly positive marginal utility, the risk premium is at most of order $h^2$, reflecting second-order rather than first-order risk aversion. The distinction is economically meaningful: a first-order risk premium implies that the marginal cost of introducing risk at certainty is strictly positive, whereas a second-order premium implies that this marginal cost vanishes.

The distinction between first- and second-order risk aversion was introduced by \citet{SegalSpivak1990}, who show that first-order risk aversion can support full insurance even when coverage carries a positive premium loading. First-order risk aversion also has important implications for asset pricing \citep{EpsteinZin1990}, and experimental evidence documents both first- and second-order risk-aversion behavior \citep{LoomesSegal1994}. A complementary motivation comes from the calibration theorem of \citet{R2000calibration}, which shows that, under expected utility, appreciable aversion to modest risks over a range of wealth levels implies implausibly extreme aversion to large risks. This highlights the limitations of explaining small-stakes risk aversion solely through the curvature of a concave Bernoulli utility function. Consistent with this concern, empirical studies of insurance choices document substantial aversion to modest risks and the importance of probability distortions \citep{Sydnor2010,BarseghyanEtAl2013}.

Importantly, Assumption~\ref{ass:F} requires first-order risk aversion only at some positive utility-index levels arbitrarily close to the outside option, normalized to zero. In this sense, the assumption is relatively permissive: it does not require first-order risk aversion at every nearby level or impose a uniform positive lower bound on $k(z)$ as $z\downarrow0$; in particular, $k(z)$ may converge to zero. At the same time, first-order risk aversion only at the outside option itself does not satisfy Assumption~\ref{ass:F}.

Below we discuss examples of non-EU preferences that satisfy Assumptions~\ref{ass:R} and~\ref{ass:F}.

\paragraph{Biseparable preferences.}
A broad class of non-expected-utility preferences, known as \emph{biseparable preferences}, admits a binary-lottery representation
\begin{equation}\label{eq:binary_separable}
U((1-p)\delta_x+p\delta_y)
=v^{-1}\left((1-g(p))v(x)+g(p)v(y)\right),
\qquad x<y,
\end{equation}
where $v\in C^1$ is strictly increasing with $v'>0$, and $g$ is a continuous increasing weighting function with $g(0)=0$ and $g(1)=1$.
The normalized risk premium satisfies
\begin{equation}\label{eq:binary_k}
k(z)=1-2g(1/2),
\end{equation}
with locally uniform convergence. Under the maintained SOSD assumption, $g(1/2)<1/2$ whenever $g$ differs from the identity.
Consequently, every such preference with nontrivial binary weighting satisfies Assumptions~\ref{ass:R} and~\ref{ass:F}.
This conclusion uses only the binary representation, not a particular formula for the evaluation of lotteries with more than two outcomes.  In the context of subjective uncertainty, 
\citet{GhirardatoMarinacci2001} argue that the biseparable preferences model is the most general framework that achieves a separation between cardinal utility and a unique representation of beliefs.

The risk-averse \emph{constant-risk-aversion} (CRA) preferences of
\citet{SafraSegal1998}, studied in 
\citet*{AhnZhangZhang2025}, are an important subclass. Their binary
representation has $v(z)=z$. Thus, the present assumptions
retain the strictly risk-averse CRA examples while going beyond
constant risk aversion and linear utility indices.
Three familiar models illustrate the range of binary-separable
preferences covered by our assumptions:

\emph{Rank-dependent utility.}
For a lottery $l$ with quantile function $F_l^{-1}$, the certainty
equivalent can be written as
\[
 U(l)=v^{-1}\!\left(
  \int_0^1 v(F_l^{-1}(t))\,d[1-g(1-t)]\right).
\]
If $v$ is concave and $C^1$ with $v'>0$, and $g$ is continuous,
strictly increasing, convex, and nonidentity, then $U$ respects strict
FOSD and SOSD and satisfies Assumptions~\ref{ass:R} and~\ref{ass:F}.
Yaari's dual utility is the special case $v(z)=z$
\citep{QUIGGIN1982323,yaari1987dual}.

\emph{Disappointment aversion.}
For \citet{gul1991}'s model with $\beta>0$ and an increasing,
concave $C^1$ index $v$ with $v'>0$, the certainty equivalent $c=U(l)$
solves
\[
 v(c)=\E_l[v(X)]-\beta\E_l[(v(c)-v(X))_+].
\]
Its binary weighting function is
\[
 g(p)=\frac{p}{1+\beta(1-p)},
 \qquad k(z)=\frac{\beta}{2+\beta}>0.
\]
The model respects strict FOSD and SOSD and satisfies
Assumptions~\ref{ass:R} and~\ref{ass:F}.

\emph{Mean--absolute-deviation preferences.}
A utility-index version of the mean--absolute-deviation specification
in \citet{blavatskyy2010} is
\begin{equation}\label{eq:mad}
 U(l)=v^{-1}\!\left(
  \E_l[v(X)]-\kappa\E_l\left|v(X)-\E_l[v(X)]\right|
 \right),\qquad 0<\kappa<1/2,
\end{equation}
where $v$ is increasing, concave, and $C^1$, with $v'>0$.
For binary lotteries, $g(p)=p-2\kappa p(1-p)$, so $k(z)=\kappa>0$.
The model respects strict FOSD and SOSD, including when $v$ is
nonlinear.

\paragraph{Cumulative prospect theory.}
The model of \citet{TverskyKahneman1992} allows different weighting
functions $g^+$ and $g^-$ for gains and losses and a value index that
may have a kink at the reference point. With the reference fixed at
zero, a shrinking symmetric risk centered at $z>0$ lies entirely in
the gain domain. If the gain index is $C^1$ with positive derivative
there, the local coefficient is
\[
 k(z)=1-2g^+(1/2).
\]
Thus, $g^+(1/2)<1/2$ gives the local conditions
\ref{ass:R} and~\ref{ass:F}, even with a kink at zero.
This calculation does not by itself verify our maintained global SOSD
assumption: common cumulative-prospect-theory specifications can
violate it. See \citet{SchmidtZank2008} for restrictions under which
cumulative prospect theory respects SOSD.

\paragraph{Cautious expected utility.}
\citet{CerreiaVioglioDillenbergerOrtoleva2015} study preferences
represented by the lowest expected-utility certainty equivalent across
a family $\mathcal W$:
\begin{equation}\label{eq:ceu}
 U(l)=\inf_{v\in\mathcal W}v^{-1}(\E_l[v(X)]).
\end{equation}
This representation can either fail or satisfy our conditions. A
finite family of smooth, increasing, concave indices has $k\equiv0$,
and therefore fails~\ref{ass:F}. In contrast, for $0<\sigma<1$ the family
$v_t(x)=x-(1-\sigma)(x-t)_+$, indexed by $t\in Z$, generates a cautious
preference with
\[
 k_h(z)=\frac{1-\sigma}{1+\sigma}>0.
\]
The same preference admits a representation using only smooth,
strictly increasing and concave indices. Thus, what matters is
uniformity of smoothness across the representing family, not
smoothness of each constituent index. Appendix~\ref{app:examples}
verifies these claims.
\medskip

The preceding examples illustrate the breadth of non-EU
preferences covered by our assumptions. Nevertheless, our conditions are not universally satisfied
and are distinct from other restrictions considered in
the literature.

First, smooth risk-averse expected utility satisfies
Assumption~\ref{ass:R} with $k\equiv0$ and therefore fails
Assumption~\ref{ass:F}. More generally, a single strictly
increasing, concave expected-utility index cannot satisfy
both assumptions: although kinks can generate first-order
risk premia, the resulting coefficient violates the
continuity required by Assumption~\ref{ass:R}. Even non-EU preferences may exhibit only second-order
risk aversion. For example, the mean--variance certainty
equivalent $U(l)=\E_l[X]-c\Var_l(X)$, with sufficiently
small $c>0$ on the bounded domain, satisfies
$k_h(z)=ch\to0$.

Second, our conditions differ from the uniformly not quasi-concave (NQC) property of \citet{RiveraStrack2025}. Here we apply NQC to lotteries over utility-index values in $Z$. NQC requires that, for any two distinct indifferent lotteries strictly preferred to the worst outcome, some mixture of them is strictly less preferred than either lottery. Thus, NQC concerns preferences over mixtures of arbitrary lotteries, whereas Assumptions~\ref{ass:R} and~\ref{ass:F} concern local risk premia for small symmetric binary risks near certainty. Neither set of conditions implies the other, even under our maintained dominance assumptions. In particular, the disappointment-averse preferences of \citet{gul1991} satisfy our assumptions but violate NQC because they exhibit \emph{betweenness}: mixtures of indifferent lotteries remain indifferent. Conversely, NQC does not imply first-order risk aversion near certainty, as demonstrated by the counterexample in Appendix~\ref{app:NQC}. Hence, the two approaches identify distinct and complementary properties of non-EU risk preferences that can facilitate full-surplus extraction.

\subsection{Information preferences}\label{section_info}

The buyer's \emph{information preference} governs his evaluation of compound lotteries over terminal utility-index values. It is represented by a functional $\mathcal U:\Gamma(Z)\to\mathbb R$ that extends his one-stage risk preference $U$, so that $\mathcal U(l)=U(l)$ for every $l\in\mathcal L(Z)$.

In the baseline model, we impose \emph{consequentialism}: at every decision history, including those following deviations, the same $\mathcal U$ evaluates the continuation compound lotteries. Thus, the buyer's evaluation of a continuation depends only on the induced compound lottery over terminal utility-index values, not on the path leading to the current node, unrealized branches, or the number of stages already elapsed.\footnote{This follows the atemporal conditional-lottery formulation of consequentialism in \citet{Karni1991}, under which continuation rankings are independent of the larger lottery in which they are embedded.} Effects of previous actions on terminal transfers are included in the continuation outcomes. Consequentialism does not require dynamic consistency or reduction of compound lotteries, and allows preferences to depend on how uncertainty is resolved over the remaining stages.


We additionally assume that stages after uncertainty about the terminal utility-index value has been resolved are irrelevant.  Specifically, if the terminal utility-index value is certain conditional on the next draw, the continuation is evaluated by applying $U$ to the distribution of these conditional values. In particular, a continuation that delivers a certain terminal utility-index value $z$ is evaluated as $z$, regardless of when allocation and payment occur. 

This restriction is separate from consequentialism.  It allows the buyer to care about how uncertainty is resolved, but rules out additional utility or disutility from stages after its complete resolution, such as any direct delay or processing costs. Beyond these restrictions, we leave the evaluation of compound lotteries unrestricted. In Section~\ref{sec:frames}, we further relax the baseline formulation by allowing risk preferences to vary across decision situations and dispensing with the need for well-defined preferences over genuinely multistage risks.

We allow the buyer to be dynamically inconsistent, but assume that he is sophisticated: at each decision node, the current self correctly anticipates the choices of future selves. We seek a pure-strategy subgame-perfect equilibrium of this intrapersonal game in which the buyer reports truthfully, without requiring that this equilibrium be unique. The seller commits to the mechanism. Consumption and settlement occur only at termination, and randomization stages have no direct time cost, as in an atemporal dynamic-choice environment \citep{Machina1989}.

Three illustrative examples of information preferences are recursive utility, multi-self utility, and belief-based utility. Recursive utility $\mathcal U^R$ evaluates compound lotteries by applying $U$ backward, one stage at a time, to the certainty equivalents of continuation lotteries. It preserves dynamic consistency but may violate reduction of compound lotteries. In contrast, multi-self utility $\mathcal U^M(\gamma)=U(\bar\gamma)$ evaluates compound lotteries using only their reduced terminal distributions. It preserves reduction of compound lotteries but may exhibit dynamic inconsistency.  These two approaches are familiar from \citet{Segal1990} and \citet{Dillenberger2010}. 

Our framework also accommodates information preferences that violate both properties. One example is belief-based utility, as in \citet{DillenbergerRaymond20}, which allows the buyer's evaluation to depend on how beliefs about terminal outcomes evolve across stages, provided that the specification satisfies our maintained restrictions.\footnote{See \citet*{AhnZhangZhang2025} for a more detailed discussion of these examples.}

The generality of the information preferences allowed here also warrants a clarification of our full-surplus benchmark. Recall that $R^*$ is defined in terms of the buyer's willingness to pay for certain allocation. Under general non-EU preferences, however, this willingness to pay need not be an upper bound on the expected payment that the seller can extract through stochastic payments, even when allocation is certain. One sufficient condition for such an upper bound is that compound payment risk cannot benefit the buyer relative to paying its expected value. Specifically, suppose that, for every $\theta\in\Theta$ and every $\gamma\in\Gamma(S)$ that allocates the object with probability one,
\[
\mathcal U(\gamma_\theta)
\leq
u\left(\theta,1,\mathbb E_{\bar\gamma}[\tau]\right).
\]
Then individual rationality implies that
$\mathbb E_{\bar\gamma}[\tau]\leq w(\theta)$.
We do not impose this additional condition, as it is not needed for any of our results.

\subsection{Seller's Information}\label{sec:seller_info}

In the baseline model, the buyer has a privately known type $\theta$ and fixed preferences $u$, $U$, and $\mathcal U$ throughout the mechanism. The seller knows the type space $\Theta$ and the deterministic utility function $u$, but need not know the buyer's type $\theta$ or its distribution $\mathcal{F}$. As discussed in Section~\ref{sec:unknownu}, this formulation also accommodates privately known deterministic utility, provided that the possible utility functions belong to a known one-dimensional ordered family.

Regarding risk preferences, the seller knows only that $U\in\Uset$, where $\Uset$ is a known nonempty class of continuous, normalized functionals satisfying strict FOSD and SOSD. The seller need not know which functional in $\Uset$ represents the buyer's risk preference.

Regarding information preferences, the seller knows only that $\mathcal U$ extends the buyer's actual risk preference $U$ and satisfies the restrictions introduced in Section~\ref{section_info}. In particular, the seller need not know whether the buyer is dynamically consistent, respects reduction of compound lotteries, or has particular preferences regarding the resolution of uncertainty.

The seller's uncertainty about the buyer's risk preference motivates class-level counterparts of Assumptions~\ref{ass:R} and~\ref{ass:F}. Since we seek a single mechanism that works for every $U\in\Uset$, the relevant object is the smallest normalized risk premium across all possible risk preferences. Define
\begin{equation}\label{eq:kh_star}
 k_h^*(z):=\inf_{U\in\Uset}
 \frac{z-U(\tfrac12\delta_{z-h}+\tfrac12\delta_{z+h})}{h},
\end{equation}
whenever $h>0$ and $z-h,z+h\in Z$. Thus, $k_h^*(z)$ is a lower bound on the normalized risk premium that the seller can guarantee without knowing the buyer's actual risk preference. Whenever the limit exists, define
\[
 k^*(z):=\lim_{h\downarrow0}k_h^*(z).
\]
We introduce the following two assumptions on $\Uset$.

\begin{assumption}[Uniform-envelope regularity]{R}\label{ass:Rprime}
There exists $\rho>0$, with $[0,\rho]\subset Z$, such that
$k^*(z)$ exists for every $z\in(0,\rho)$ and is continuous on
$(0,\rho)$. Moreover, for every compact interval
$J\subset(0,\rho)$,
\[
 \lim_{\varepsilon\downarrow0}
 \sup_{\substack{z\in J\\0<h\leq\varepsilon}}
 |k_h^*(z)-k^*(z)|=0.
\]
\end{assumption}

\begin{assumption}[Common first-order risk aversion near zero]{F}
\label{ass:Fprime}
For every $\varepsilon>0$, there exists $z\in(0,\varepsilon)$
at which $k^*(z)$ exists and $k^*(z)>0$.
\end{assumption}

Assumptions~\ref{ass:Rprime} and~\ref{ass:Fprime} are the class-level counterparts of Assumptions~\ref{ass:R} and~\ref{ass:F}, respectively. When $\Uset$ is a singleton, they reduce exactly to the corresponding individual assumptions. As before, Assumption~\ref{ass:Rprime} is a regularity condition, now imposed on the lower envelope of normalized risk premiums rather than on each individual preference. Assumption~\ref{ass:Fprime} is the substantive restriction: at some positive utility-index levels arbitrarily close to zero, the buyer exhibits first-order risk aversion uniformly across all risk preferences that the seller considers possible.

For all the admissible examples in
Section~\ref{sec:RF example} that satisfy Assumptions~\ref{ass:R} and~\ref{ass:F}, the limiting normalized risk premium is a strictly positive constant at all sufficiently small positive utility-index levels. Consequently, any finite collection of these preferences satisfies Assumptions~\ref{ass:Rprime} and~\ref{ass:Fprime}.
Thus, although Assumptions~\ref{ass:Rprime} and~\ref{ass:Fprime} impose additional requirements, they do not exclude any of the economically meaningful classes of non-EU preferences in Section~\ref{sec:RF example}. The seller may therefore be uncertain not only about the parameters of a particular preference model but also about which preference model describes the buyer.

Our assumptions also accommodate infinite classes of risk preferences. For example, consider the class of disappointment-averse preferences with a linear utility index and an unknown disappointment-aversion parameter $\beta\geq\underline\beta>0$. For every preference in this class,
\[
 k_h(z)=\frac{\beta}{2+\beta},
\]
and hence
\[
 k_h^*(z)=k^*(z)
 =\frac{\underline\beta}{2+\underline\beta}>0.
\]
Thus, Assumptions~\ref{ass:Rprime} and~\ref{ass:Fprime} hold even though the seller does not know the buyer's disappointment-aversion parameter.\footnote{In contrast, if the possible values of $\beta$ include arbitrarily small positive values, every individual preference satisfies the individual assumptions, but Assumption~\ref{ass:Fprime} fails.}

In summary, the seller needs to know neither the buyer's type distribution nor the buyer's exact risk and information preferences. It suffices to know the one-dimensional ordered family of deterministic utility functions and a class $\Uset$
of possible risk preferences satisfying our assumptions. We next introduce the class of dynamic mechanisms within which we establish robust full-surplus extraction.

\section{Mechanisms}\label{sec:mechanisms}

We consider finite-stage direct mechanisms. In a \emph{$K$-stage direct mechanism}, the buyer may be asked to report
his type at each of up to $K$ stages. In each active stage $k$, the
buyer reports $\hat\theta^k\in\Theta$, after which the seller draws
a random number $r^k\in[0,1]$ independently from the uniform
distribution. Each random draw is immediately revealed to the buyer.
The mechanism may terminate before stage $K$.

Let $\hat{\boldsymbol\theta}=(\hat\theta^1,\ldots,\hat\theta^K)$
and $\boldsymbol r=(r^1,\ldots,r^K)$ denote the reporting profile
and the random draws, respectively, on a complete $K$-stage path.
The mechanism specifies an allocation rule
\[
P:\Theta^K\times[0,1]^K\to\{0,1\}
\]
and a transfer rule
\[
B:\Theta^K\times[0,1]^K\to[-\bar\tau,\bar\tau],
\]
both Borel measurable. These rules determine the terminal allocation
and transfer as functions of the reports and realized random draws.
For paths that terminate before stage $K$, the mechanism specifies
when termination occurs, and the terminal outcome depends only on
the history realized up to that point. Unused reports and draws
can be added without affecting the outcome.

For each $1\leq k\leq K$, write
\[
h^{k-1}=(\hat{\boldsymbol\theta}^{k-1},
\boldsymbol r^{k-1})
\]
for a nonterminated history, with $h^0=\emptyset$.
For a buyer of true type $\theta$, let
$\gamma_\theta(\theta'\mid h^{k-1})$
denote the compound lottery over terminal utility-index values
induced by reporting $\theta'$ at stage $k$ and reporting
truthfully at all subsequent stages.

The utility of the stage-$k$ self from this reporting strategy is
\[
V(\theta,\theta'\mid h^{k-1})
=\mathcal U\bigl(\gamma_\theta(\theta'\mid h^{k-1})\bigr).
\]
Write
\[
V(\theta\mid h^{k-1})
=V(\theta,\theta\mid h^{k-1})
\]
for truthful continuation utility.

A mechanism satisfies \emph{stage-wise incentive compatibility}
(IC) if, after every active history, the buyer weakly prefers
truthful reporting to any misreport, given subsequent truth-telling:
\begin{equation}\label{eq:IC}
V(\theta\mid h^{k-1})
\geq V(\theta,\theta'\mid h^{k-1}),
\qquad \forall\theta,\theta'\in\Theta.
\end{equation}
Similarly, \emph{stage-wise individual rationality} (IR) requires
\begin{equation}\label{eq:IR}
V(\theta\mid h^{k-1})\geq0,
\qquad \forall\theta\in\Theta.
\end{equation}
Both requirements apply after every history, including those following earlier misreports. Stage-wise IC ensures that truthful reporting is optimal given truthful continuation by future selves, while stage-wise IR ensures that the buyer weakly prefers truthful continuation to opting out, which generates utility $0$. By backward induction, these conditions characterize truthful reporting and continued participation as a pure-strategy subgame-perfect equilibrium of the intrapersonal game described in Section~\ref{section_info}.

A mechanism is \emph{robustly implementable} if it satisfies stage-wise IC and stage-wise IR for every $U\in\Uset$ and every admissible information preference
$\mathcal U$ extending $U$.

For later use, we define a class of mechanisms that eliminate the buyer's exposure to terminal utility-index risk under truthful continuation, even following earlier deviations.

\begin{definition}[Full insurance]\label{def:FI}
A direct mechanism $(P,B)$ provides \emph{full insurance} if, for every stage $k$, every active history $h^{k-1}$, and every true type $\theta$, truthful reporting from stage $k$ onward yields a constant terminal utility-index value, independent of all remaining random draws.
\end{definition}

In a full-insurance mechanism, after \emph{any history}, a buyer who reports truthfully from that stage onward faces no uncertainty about the terminal utility-index value, although the allocation and transfer may themselves remain random. Specifically, if the constant utility-index value is $v=V(\theta\mid h^{k-1})$, the transfer must be $T(\theta,v)$ when the buyer receives the object and $T_0(v)$ when the buyer does not. These transfers ensure that the buyer receives the same utility-index value regardless of the realized allocation.

Full insurance greatly simplifies the buyer's reporting decision after any history. Given truthful reporting by future selves, a truthful report guarantees a certain terminal utility-index value, whereas a misreport may expose the current self to risk. However, conditional on the next random draw, the terminal utility-index value is certain, regardless of whether the mechanism terminates immediately or continues to subsequent stages.  By our assumption that stages after uncertainty has been resolved are irrelevant, the current self evaluates this continuation using only his one-stage risk preference $U$.
Consequently,  implementability of a
full-insurance mechanism depends on the buyer's one-stage
risk preference $U$, but not on how he evaluates
genuinely multistage risks.

\section{Robust Full Surplus Extraction}\label{subsec:FSE}
We now present our main result: under Assumptions~\ref{ass:Rprime} and~\ref{ass:Fprime}, the seller
can achieve robust full-surplus extraction using a full-insurance
mechanism, despite having very limited information about the buyer.
Importantly, under Assumption~\ref{ass:Rprime}, Assumption~\ref{ass:Fprime} is also necessary for robust
full-surplus extraction within the class of   full-insurance
mechanisms.

We begin with an implication of Assumptions~\ref{ass:Rprime} and~\ref{ass:Fprime}. Although Assumption~\ref{ass:Fprime} requires a common first-order effect only at some utility-index levels arbitrarily close to zero, the regularity imposed by Assumption~\ref{ass:Rprime} ensures that the effect persists uniformly over a small interval around each such level. The following lemma makes this observation precise: the risk premium for a symmetric binary lottery is bounded below by a positive fraction of its stakes, uniformly across all $U\in\Uset$. SOSD further extends this bound to binary lotteries with unequal probabilities.

\begin{lemma}[Uniform local binary risk aversion]\label{lem:FSE_local}
Maintain the baseline assumptions and suppose Assumptions~\ref{ass:Rprime} and~\ref{ass:Fprime} hold. For every $\varepsilon>0$, there exist
$0<\underline d<\overline d<\min\{\varepsilon,\rho\}$ and
$\eta\in(0,1/2)$ such that, for every $U\in\Uset$ and
$\underline d\leq x\leq y\leq\overline d$,
\begin{align}
 U(\tfrac12\delta_x+\tfrac12\delta_y)
 &\leq\frac{x+y}{2}-\eta(y-x),\label{eq:fair}\\
 U((1-p)\delta_x+p\delta_y)
 &\leq(1-p)x+py-2\eta\min\{p,1-p\}(y-x),
 \quad p\in[0,1].
 \label{eq:binary}
\end{align}
\end{lemma}

We are now ready to present our main result. Under the baseline assumptions and Assumption~\ref{ass:Rprime},
the seller can achieve full-surplus extraction using finite,
robustly implementable full-insurance mechanisms if and only if there is common first-order risk aversion near zero.

\begin{theorem}[Full-surplus extraction]\label{thm:FSE}
Maintain the baseline assumptions and suppose Assumption~\ref{ass:Rprime} holds.
If Assumption~\ref{ass:Fprime} holds, then for every $\varepsilon>0$, there exists a single
robustly implementable full-insurance direct mechanism,
independent of the type distribution $\mathcal{F}$.
Its truthful utility index $V_\varepsilon(\theta)$,
allocation probability $q_\varepsilon(\theta)$,
expected payment $b_\varepsilon(\theta)$,
and expected revenue $R_\varepsilon$ satisfy
\[
\begin{gathered}
0<V_\varepsilon(\theta)<\varepsilon,\qquad
q_\varepsilon(\theta)>1-\varepsilon,\qquad
0\leq w(\theta)-b_\varepsilon(\theta)<\varepsilon
\quad\text{for every }\theta\in\Theta,\\
0\leq R^*-R_\varepsilon<\varepsilon \quad\text{for every type distribution }\mathcal{F}.
\end{gathered}
\]

Conversely, if Assumption~\ref{ass:Fprime} fails, then
for every type distribution $\mathcal{F}$,  there exists $\Delta>0$ such that
every robustly implementable full-insurance mechanism earns
expected revenue at most $R^*-\Delta$.
\end{theorem}

The intuition for sufficiency is that full insurance eliminates risk under truthful continuation, while misreporting can expose the buyer to risk. The uniform first-order risk-aversion bound in Lemma~\ref{lem:FSE_local} allows even arbitrarily small risks to discourage nearby misreports: the resulting risk premium is of the same order as the potential gain from misreporting. The mechanism exploits this property through repeated sequences of binary draws, gradually creating opportunities to allocate the object while keeping the buyer's initial information rent small. The law of large numbers allows these allocation opportunities to arise with high probability, and sufficiently many repetitions make the overall allocation probability arbitrarily close to one. Since all incentive comparisons are valid for every $U\in\Uset$ and involve only one-stage risks, the construction is robust to both risk and information preferences.

The necessity argument exploits the robustness requirement in the opposite direction. Since stage-wise IC must hold for every $U\in\Uset$, it must also hold when deviations are evaluated using the upper-envelope functional $\widehat U(l):=\sup_{U\in\Uset}U(l).$ Under Assumption~\ref{ass:Rprime}, failure of Assumption~\ref{ass:Fprime} implies that small risks near zero have no first-order risk premium under $\widehat U$. Using the recursive extension of
$\widehat U$, we show that robust IC then implies a
local envelope condition linking the buyer's information
rent to his allocation probability. Thus, allocating
the object with high probability necessarily generates
information rents, while reducing these rents requires
giving up some gains from trade. This trade-off yields
a strictly positive revenue gap that is independent
of the mechanism and its finite horizon.

The necessity result is a characterization within the class of finite full-insurance mechanisms under our maintained assumptions. It does not rule out robust full-surplus extraction through mechanisms that do not provide full insurance. Nor does it rule out full-surplus extraction for particular specifications of risk and information preferences when robustness across the  entire class is not required.

We conclude by discussing the role of SOSD in our characterization. Under expected utility, SOSD is equivalent to $U(l)\leq\E_l[z]$ for every lottery $l$. For non-EU preferences, however, these two conditions are no longer equivalent. SOSD, often referred to as \emph{strong risk aversion}, is more restrictive than the latter condition, known as \emph{weak risk aversion}.

Our sufficiency result continues to hold when SOSD is replaced by weak risk aversion, provided that $u_{\theta\theta}(\theta,1,\tau)$ exists and is continuous. However, under weak risk aversion, Assumption~\ref{ass:Fprime} is no longer necessary for robust full-surplus extraction. Appendix~\ref{app:weak} establishes the extended sufficiency result and provides an explicit counterexample to necessity.

\section{Extensions}\label{sec:extensions}
\subsection{Private deterministic utility}\label{sec:unknownu}

In the baseline model, the seller knows the buyer's type-indexed deterministic utility function $u$ but faces uncertainty about the buyer's risk and information preferences. We can further relax this requirement by allowing the seller to be uncertain about which deterministic utility function describes the buyer. For example, the seller may consider several candidate utility specifications without knowing which one is correct or how likely each one is.

The key observation is that this additional uncertainty can be incorporated into the buyer's private type. Specifically, if the possible utility functions can be represented by a known one-dimensional family indexed by $\theta\in[0,1]$, and this family satisfies the assumptions of Section~\ref{sec:outcomes}, the seller can treat the identity of the buyer's utility function as part of his privately known type. These assumptions require the candidate functions to be consistently ordered across all feasible transfers, with a common positive lower bound on $u_\theta(\theta,1,\tau)$, and utility from not receiving the object to be identical across types.

Under these conditions, the sufficiency results of Theorems~\ref{thm:FSE}--\ref{thm:frames} continue to hold. Importantly, because our full-surplus-extraction results do not require knowledge of the type distribution $\mathcal{F}$, the seller also need not know the probabilities of the different candidate utility functions. She only needs to know the family of possible functions and its ordering.

\subsection{Consequentialism and Framing}\label{sec:frames}

Under full consequentialism, the buyer evaluates continuation compound lotteries using the same preference functional $\mathcal U$ at every decision history, independently of the path leading to that history or the larger mechanism in which the continuation is embedded. In particular, his risk preference remains fixed across decision histories, and his evaluation of any continuation depends only on the induced compound lottery over terminal utility-index values.

Our full-insurance construction requires substantially less.
The key observation is that, at every reporting history,
truthful continuation delivers a certain terminal utility-index
value $v$, while a current misreport, followed by truthful
reporting by future selves, induces a lottery $l$ whose terminal
utility-index uncertainty is fully resolved by the next
random draw. Moreover, the construction establishes
\[
    U(l)\leq v
    \qquad\text{for every }U\in\Uset.
\]
Thus, the incentive comparison is valid regardless of which
risk preference in $\Uset$ governs the current decision.

This observation suggests relaxing full consequentialism along
two dimensions. First, we need only restrict the evaluation
of continuation compound lotteries whose terminal utility-index
risk is fully resolved by the next draw. The buyer need not
even have well-defined or stable preferences over genuinely
multistage risks. Second, the risk preference governing
these one-step comparisons need not remain fixed across
decision histories. It may depend on the buyer's type,
the current stage, previous actions and random draws, or,
more generally, the context in which the decision is made.

To formalize these
two relaxations, we follow  the choice-with-frames approach of
\citet{SalantRubinstein2008} by allowing the buyer's preferences
to depend on the decision situation.
Let $\mathfrak F$ be an arbitrary measurable space of frames.
At a decision node of stage $k$, write
\[
    \mathfrak d
    =(\mathsf M,k,h^{k-1},A(h^{k-1}),\xi),
    \qquad \xi\in\mathfrak F,
\]
where $\mathsf M$ specifies the entire mechanism, including
its presentation, $h^{k-1}$ is the realized history,
$A(h^{k-1})$ is the current menu of actions, and $\xi$
captures any additional contextual information.

The frame need not be determined by the realized history
or the buyer's type. It may depend on the entire mechanism,
including unrealized branches and the presentation of
alternatives, as well as on previous experiences or private
contextual information. Frames may change after any action
or random draw, including following deviations. We allow any measurable frame process under which the next public draw remains uniformly distributed conditional
on the buyer's information at the time of reporting,
including the current frame.
The seller need not observe or know the frames.

A continuation plan is \emph{one-step resolved for type
$\theta$} if, conditional on the next public random draw,
its terminal utility-index value is certain, given the
specified continuation behavior. Allocation, payment,
and additional decisions may occur later, but they leave
no further uncertainty about that terminal index. For each type $\theta$ and decision situation $\mathfrak d$,
let $\succeq_{\theta,\mathfrak d}$ denote the buyer's
conditional preference over one-step resolved continuation plans.

\begin{definition}[Framed one-step consequentialism]
\label{def:framed}
At every type $\theta$ and framed decision situation
$\mathfrak d$, there exists a single functional
$U_{\theta,\mathfrak d}\in\Uset$ such that, for any two
one-step-resolved continuation plans $\gamma,\gamma'$,
\begin{equation}\label{eq:framed}
    \gamma\succeq_{\theta,\mathfrak d}\gamma'
    \quad\Longleftrightarrow\quad
    U_{\theta,\mathfrak d}(L_\gamma)
    \geq U_{\theta,\mathfrak d}(L_{\gamma'}),
\end{equation}
where $L_\gamma$ denotes the induced one-stage lottery
over terminal utility-index values.
\end{definition}

The definition restricts how frames affect preferences,
rather than what information frames may contain. At a
fixed decision situation, the same
$U_{\theta,\mathfrak d}$ ranks all one-step-resolved
continuation lotteries. Thus, two such continuations inducing the
same terminal-index distribution are indifferent, and
certain terminal-index values retain their common
evaluation. However, the functional may vary arbitrarily
across types and decision situations, even when the
continuation lotteries are identical.


Preferences over genuinely multistage continuations remain
unrestricted. The definition nevertheless excludes additional
utility consequences from waiting, announcements, or changes
in expectations when these prevent one-step-resolved
continuations from satisfying \eqref{eq:framed}.
Such effects require a different specification.

We maintain the baseline equilibrium concept: truthful
reporting must be optimal at every framed decision situation,
given truthful reporting by future selves. We do not require
the truthful equilibrium to be unique.

\begin{theorem}[Robustness to frames and changing risk preferences]
\label{thm:frames}
Maintain the deterministic-utility assumptions and the
static dominance assumptions on $\Uset$. Suppose Assumption~\ref{ass:Rprime}
holds.
If Assumption~\ref{ass:Fprime} holds, then for every $\varepsilon>0$,
there exists a single full-insurance direct mechanism, independent
of the type distribution $\mathcal{F}$ and implementable under every
admissible specification satisfying
Definition~\ref{def:framed}.
Its truthful utility index $V_\varepsilon(\theta)$,
allocation probability $q_\varepsilon(\theta)$,
expected payment $b_\varepsilon(\theta)$,
and expected revenue $R_\varepsilon$ satisfy
\[
\begin{gathered}
0<V_\varepsilon(\theta)<\varepsilon,\qquad
q_\varepsilon(\theta)>1-\varepsilon,\qquad
0\leq w(\theta)-b_\varepsilon(\theta)<\varepsilon
\quad\text{for every }\theta\in\Theta,\\
0\leq R^*-R_\varepsilon<\varepsilon \quad\text{for every type distribution }\mathcal{F}.
\end{gathered}
\]

Conversely, if Assumption~\ref{ass:Fprime} fails, then for every type distribution $\mathcal{F}$, there exists $\Delta>0$ such that
every full-insurance mechanism that is implementable under
every admissible framed specification earns expected
revenue at most $R^*-\Delta$.
\end{theorem}

The sufficiency argument follows directly from the
full-insurance construction. At every decision situation,
truthful continuation delivers a certain index $v$,
while a current deviation, followed by future truth,
induces a one-step-resolved lottery $l$. Since the
construction guarantees $U(l)\leq v$ for every
$U\in\Uset$, truthful reporting is optimal under
whichever $U_{\theta,\mathfrak d}$ governs the current
decision. Backward induction establishes incentive
compatibility and individual rationality after every history and under every
admissible frame assignment. The allocation and
revenue calculations are unchanged.

For necessity, robustness is required across all
admissible framed preferences. This class includes
the baseline fixed-preference consequentialist
specifications, so the necessity argument of
Theorem~\ref{thm:FSE} continues to apply.
In particular, the theorem does not claim that Assumption~\ref{ass:Fprime}
is necessary under any individual frame process.

The flexibility of framed one-step consequentialism allows us to accommodate several economically relevant forms of context-dependent risk preferences. For instance, previous outcomes can influence subsequent risk-taking.
\citet{ThalerJohnson1990} document the effects of prior
gains and losses on risky choices, while
\citet{PostEtAl2008} find that risk attitudes in a
sequential large-stakes decision problem depend on
earlier outcomes. Such behavior suggests that the
seller's own randomization may change the buyer's
risk preferences at subsequent stages.

Framing provides a distinct source of context dependence.
Preferences may depend on the presentation of the
mechanism, the available menu, or alternatives that
were not chosen. For example,
\citet{ostrizek2023screening} study how frames and
unchosen alternatives affect behavior in dynamic
screening. Our theorem addresses a different robustness
question: the seller need not know how these features
select the buyer's current risk preference, provided
that preference belongs to the common admissible class.
We conclude this section with an illustrative example. 

\begin{example}[History- and frame-dependent probability weighting]
\label{ex:frames}
Consider linear-index rank-dependent utility with
probability-weighting function
\[
    g_\lambda(p)=p-\lambda p(1-p),
    \qquad
    \lambda=\lambda_{\theta,\mathfrak d}
    \in[\underline\lambda,\overline\lambda],
    \quad
    0<\underline\lambda\leq\overline\lambda<1.
\]
The parameter $\lambda$ may depend arbitrarily on the
buyer's type, the stage, previous reports and random draws, the current
menu, and its frame.

Each functional is continuous, normalized, strictly
FOSD-monotone, and respects SOSD. Its normalized
risk premium satisfies
\[
    k_h(z)=\frac{\lambda}{2}.
\]
Consequently, the class of these functionals satisfies
Assumptions~\ref{ass:Rprime} and~\ref{ass:Fprime}, with
\[
    k^*(z)=\frac{\underline\lambda}{2}>0,
\]
independently of how the parameter varies across
decision situations.

Thus, robust full-surplus extraction remains possible
even when the buyer's risk attitudes are shaped by the
seller's mechanism and change across decision situations
in ways unknown to the seller.
\end{example}

\subsection{Narrow Bracketing}

Our analysis so far maintains the assumption that the buyer evaluates compound lotteries over a single utility index $u(\theta,\alpha,\tau)$.   This excludes \emph{narrow bracketing}, in which the buyer evaluates risks in different dimensions of an outcome separately. In particular, even when a mechanism fully insures the buyer's aggregate utility-index value, the buyer may still experience risk in the allocation and payment dimensions. One might therefore wonder whether narrow bracketing prevents full-surplus extraction.

 A prominent application of narrow bracketing arises in models of expectation-based loss aversion, such as \citet{KoszegiRabin2006}, where gains and losses in
different consumption dimensions are evaluated separately.
 In our setting, these  dimensions are allocation and payment.
To specify how the buyer evaluates uncertainty resolved over time, we consider \emph{news utility}, as studied by \citet{KoszegiRabin2009}. Under news utility, the buyer experiences gains and losses when new information changes his expectations about future outcomes, even before allocation and payment occur. Because these gains and losses are evaluated relative to previously held expectations, the buyer's evaluation of a continuation lottery may depend on the path leading to the current decision node. This introduces a further departure from our baseline formulation.

The following example shows that neither narrow bracketing nor such history dependence necessarily precludes full-surplus extraction.

\begin{example}[Narrow bracketing with news utility]
\label{ex:narrow}

Consider a buyer with material utility
$u(\theta,\alpha,\tau)=\theta\alpha-\tau$ who evaluates news about goods consumption $\theta\alpha$ and monetary consumption $-\tau$ separately. Let $G^k=(G_k^g,G_k^m)$ denote the buyer's forecasts of
these two consumption dimensions after period $k$, given the realized history and his anticipated continuation behavior.
Following the approach of  \citet{KoszegiRabin2009}, news utility from a
change in forecasts is
\[
N(G^k\mid G^{k-1})
=
\sum_{j\in\{g,m\}}
\int_0^1
\mu\left(
F_{G_k^j}^{-1}(s)-F_{G_{k-1}^j}^{-1}(s)
\right)ds,
\]
where $F_{G_k^j}^{-1}$ denotes the quantile function
of the corresponding consumption forecast  and
\[
\mu(x)=
\begin{cases}
x/2, & x\geq0,\\
x, & x<0.
\end{cases}
\]
Thus, losses receive twice the weight of equally sized gains.

The buyer's ex ante  expected payoff is
\[
\E\left[
\theta\alpha-\tau+
\sum_{k=1}^K N(G^k\mid G^{k-1})
\right].
\]
Here, periods represent successive rounds of information
resolution, with equal weight assigned to news in every
period. We adopt the preferred personal equilibrium
concept of \cite{KoszegiRabin2009}.\footnote{With a suitable modification of the construction,
the result also extends to decreasing news weights
$\omega_k=\zeta^{k-1}$ for $\zeta<1$ sufficiently close to one.} 

In Appendix~\ref{app:narrow}, we show that there exists a finite $K$ 
such that, for every $\varepsilon>0$, there exists a mechanism with
at most $K$ periods that achieves expected revenue at least
$R^*-\varepsilon$. Truthful initial reporting is supported
in a preferred personal equilibrium with sequentially
optimal continuation choices. Notably, the horizon and
transfer bounds remain fixed as $\varepsilon\downarrow0$.

The construction exploits the cumulative losses from
repeated revisions of forecasts. Following the initial
report, the seller generates a sequence of public random
signals and then offers two contracts. The first allocates the object with probability close to one and fully insures material
utility under truthful reporting. The second guarantees
allocation but involves a monetary lottery whose distribution
depends on the preceding signals and whose uncertainty is
resolved gradually. A truthful buyer chooses the first
contract, so the preceding signals do not affect his
forecasts. By contrast, a buyer who underreports and
continues finds the second contract more attractive at
the contract-choice stage. Anticipating this choice exposes
him to substantial expected news-utility losses from the
preceding signals, making underreporting unprofitable.
Overreporting is also unprofitable. As the allocation probability under the
first contract approaches one, the seller's expected
revenue approaches $R^*$. The mechanism's construction and the detailed calculations are
provided in Appendix~\ref{app:narrow}.

\end{example}

This example illustrates that the possibility of
full-surplus extraction is not confined to preferences
that aggregate allocation and payment into a single
utility index. Unlike our preceding results, however,
the construction exploits a particular specification
of the buyer's preferences. Whether full-surplus
extraction can be achieved robustly when the seller
does not know whether the buyer engages in narrow or
broad bracketing remains an open question.




\appendix
\section{Proof of the Main Result}\label{app:main}

\begin{proof}[Proof of Lemma~\ref{lem:FSE_local}]
By Assumption~\ref{ass:Fprime}, there exists
$z_0\in(0,\min\{\varepsilon,\rho\})$ with $k^*(z_0)>0$.
By Assumption~\ref{ass:Rprime}, $k^*$ is continuous, so
$k^*(z)\geq k^*(z_0)/2$ on a sufficiently small compact
interval around $z_0$. Assumption~\ref{ass:Rprime} also implies that
$k_h^*(z)\geq k^*(z_0)/4$ throughout this interval
for all sufficiently small $h>0$.

Choose a nondegenerate interval
$[\underline d,\overline d]\subset(0,\min\{\varepsilon,\rho\})$
within this interval, with
$\overline d-\underline d$ sufficiently small.
Then the preceding bound applies with
$z=(x+y)/2$ and $h=(y-x)/2$ for every
$\underline d\leq x<y\leq\overline d$.
Hence \eqref{eq:fair} holds for every $U\in\Uset$
with $\eta=k^*(z_0)/8\in(0,1/2)$,  where the upper
bound follows from $k^*(z_0)\leq1$ by FOSD and
normalization.
The case $x=y$ follows by normalization.

For $p\leq1/2$, the fair lottery on $x$ and
$x+2p(y-x)$ is a mean-preserving contraction of
$(1-p)\delta_x+p\delta_y$. For $p\geq1/2$,
the same holds for the fair lottery on
$y-2(1-p)(y-x)$ and $y$.
Thus, SOSD and \eqref{eq:fair} imply
\eqref{eq:binary} for every $U\in\Uset$.
\end{proof}

\medskip

\begin{proof}[Proof of Theorem~\ref{thm:FSE}: Sufficiency.]

Fix $\varepsilon>0$. Recall that $u_\theta\geq m>0$ by \eqref{eq:primitive_type},
and let $M\geq m$ be a uniform upper bound on $u_\theta$.

By Lemma~\ref{lem:FSE_local} and continuity of the inverse
payment functions, there exist
$0<\underline d<\overline d<\min\{\bar v,\varepsilon\}$
and $\eta\in(0,1/2)$ such that
\eqref{eq:fair} and \eqref{eq:binary} hold for every
$U\in\Uset$, and
\[
\sup_\theta[w(\theta)-T(\theta,\overline d)]
+|T_0(\overline d)|<\varepsilon/2.
\]

By uniform continuity of $u_\theta$, there exists
$\varepsilon_0\in(0,1]$ such that
\begin{equation}\label{eq:epsilon0}
M\varepsilon_0\leq\frac{\overline d-\underline d}{4},
\qquad
|u_\theta(t,1,\tau)-u_\theta(r,1,\tau)|
\leq\eta m/2
\quad\text{whenever }|t-r|\leq\varepsilon_0.
\end{equation}

Choose $\chi\geq 2M/(m\varepsilon_0)$ and define
\begin{equation}\label{eq:psi}
\psi(\theta)=\frac{e^{\theta\chi}-1}{e^\chi-1},
\qquad
A_0=\min\left\{
\frac{\overline d-\underline d}{4},
\frac{m}{4\psi'(1)}
\right\}.
\end{equation}

We now construct a finite-stage full-insurance mechanism recursively.
We will show that it satisfies IC and IR at every history for all
admissible risk and information preferences, and achieves expected
revenue of at least $R^*-\varepsilon$ regardless of the buyer's type distribution.

\paragraph{Step 1:}
We first construct a binary compound lottery to be used
in the mechanism and specify the intended truthful
utility index $V(\theta)$.

For each integer $n\geq1$, consider $n$ independent
uniform draws $r^k\in[0,1]$, $k=1,\ldots,n$. For notational simplicity, we refer to $r^k<1/2$ as ``heads'' and $r^k\geq1/2$ as ``tails''.

Define a function
\[
a:\bigcup_{k=0}^n[0,1]^k\to[0,A_0]
\]
on the histories of these draws by backward induction,
where $\varnothing$ denotes the empty history.

After all $n$ draws, set
\[
a(r^1,\ldots,r^n)=
\begin{cases}
A_0, & \text{if the number of heads is at least }
\left\lceil\left(\frac12-\frac\eta4\right)n\right\rceil,\\
0, & \text{otherwise}.
\end{cases}
\]
At each preceding history $(r^1,\ldots,r^k)$,
$k=0,\ldots,n-1$, define
\[
a(r^1,\ldots,r^k)
=\left(\frac12+\frac\eta2\right)a(r^1,\ldots,r^k,1)
+\left(\frac12-\frac\eta2\right)a(r^1,\ldots,r^k,0).
\]
Thus, the coefficient following heads is weakly greater
than that following tails, and all coefficients lie in $[0,A_0]$.

Let $s_n$ be the probability that $a=A_0$ after
$n$ fair draws. Since the backward recursion assigns
weight $1/2-\eta/2$ to heads, whereas the actual
draws are fair, the law of large numbers implies
$a(\varnothing)\to0$ and $s_n\to1$ as $n\to\infty$.

We specify the target truthful utility index at the
initial history as
\[
V(\theta)=\frac{\underline d+\overline d}{2}
+a(\varnothing)\psi(\theta).
\]

\paragraph{Step 2:}
We now construct a $K$-stage full-insurance mechanism.
Fix integers $n,J\geq1$, to be chosen in Step~3, and set
\[
K=J(n+1)+1.
\]
We define the function
\[
b:\bigcup_{k=0}^{K}
\bigl(\Theta^k\times[0,1]^k\bigr)\to\mathbb R
\]
jointly with the allocation and transfer rules by recursion,
starting from
\[
b(h^0)=\frac{\underline d+\overline d}{2}.
\]

For each stage
\[
k=(i-1)(n+1)+j\leq K,
\qquad
i=1,\ldots,J+1,\quad j=1,\ldots,n+1,
\]
the target truthful continuation utility index is
\[
V(\theta\mid h^{k-1})
=
b(h^{k-1})
+
a(r^{(i-1)(n+1)+1},\ldots,r^{k-1})\psi(\theta).
\]
The argument of $a$ is $\varnothing$ when $j=1$,
including at the final stage $K$.
We call the pair
\[
\bigl(
a(r^{(i-1)(n+1)+1},\ldots,r^{k-1}),
b(h^{k-1})
\bigr)
\]
\emph{safe} if
\begin{equation}\label{eq:safe}
\begin{aligned}
0&\leq a(r^{(i-1)(n+1)+1},\ldots,r^{k-1})\leq A_0,\\
\frac{3\underline d+\overline d}{4}
&\leq b(h^{k-1})
\leq \frac{\underline d+3\overline d}{4}
-a(r^{(i-1)(n+1)+1},\ldots,r^{k-1}).
\end{aligned}
\end{equation}

The allocation and transfer rules
\[
P:\Theta^K\times[0,1]^K\to\{0,1\},
\qquad
B:\Theta^K\times[0,1]^K\to[-\bar\tau,\bar\tau]
\]
are defined by the following recursion. Whenever no update of $b$ is specified, set
$b(h^k)=b(h^{k-1})$.

\begin{enumerate}
\item[(i)]
For $i=1,\ldots,J$ and $j=1,\ldots,n$, consider an active
stage $k=(i-1)(n+1)+j$.
After report $\hat\theta^k$, test whether both pairs

\[
\begin{aligned}
&\left(a(r^{k-j+1},\ldots,r^{k-1},0),\,
V(\hat\theta^k\mid h^{k-1})
-a(r^{k-j+1},\ldots,r^{k-1},0)\psi(\hat\theta^k)\right),\\
&\left(a(r^{k-j+1},\ldots,r^{k-1},1),\,
V(\hat\theta^k\mid h^{k-1})
-a(r^{k-j+1},\ldots,r^{k-1},1)\psi(\hat\theta^k)\right).
\end{aligned}
\]

satisfy the safety conditions.

If both are safe, use the realized draw $r^k$ and set
\[
b(h^k)
=
V(\hat\theta^k\mid h^{k-1})
-
a(r^{(i-1)(n+1)+1},\ldots,r^k)
 \psi(\hat\theta^k).
\]
If $j=n$ and
\[
a(r^{(i-1)(n+1)+1},\ldots,r^k)=0,
\]
terminate the mechanism and assign
\[
P=0,\qquad B=T_0(V(\hat\theta^k\mid h^{k-1})).
\]
Otherwise, continue to stage $k+1$.

If either candidate pair is not safe, apply rule~(iii)
using the same report $\hat\theta^k$ and draw $r^k$.

\item[(ii)]
For $i=1,\ldots,J$, stage $k=i(n+1)$ is reached only when
\[
a(r^{(i-1)(n+1)+1},\ldots,r^{k-1})=A_0.
\]
If
\[
r^k<
\frac{[A_0-a(\varnothing)]\psi'(\hat\theta^k)}
{u_\theta\!\left(
 \hat\theta^k,1,
 T(\hat\theta^k,V(\hat\theta^k\mid h^{k-1}))
 \right)
-a(\varnothing)\psi'(\hat\theta^k)},
\]
terminate the mechanism and assign
\[
P=1,\qquad
B=T(\hat\theta^k,V(\hat\theta^k\mid h^{k-1})).
\]
If this inequality does not hold, set
\[
b(h^k)
=
b(h^{k-1})
+[A_0-a(\varnothing)]\psi(\hat\theta^k)
\]
and continue to stage $k+1$.
At that stage, the target is
\[
V(\theta\mid h^k)
=b(h^k)+a(\varnothing)\psi(\theta):
\]
when $i<J$, the next repetition begins; when $i=J$,
the next stage is $K$.

\item[(iii)]
At stage $K$, or whenever the safety test in rule~(i)
fails, terminate the mechanism and assign
\[
(P,B)=
\begin{cases}
\left(
1,\,
T(\hat\theta^k,V(\hat\theta^k\mid h^{k-1}))
\right),
&
\displaystyle
r^k<
\frac{
a(r^{(i-1)(n+1)+1},\ldots,r^{k-1})
\psi'(\hat\theta^k)}
{u_\theta\!\left(
 \hat\theta^k,1,
 T(\hat\theta^k,V(\hat\theta^k\mid h^{k-1}))
 \right)},\\[12pt]
\left(
0,\,
T_0(V(\hat\theta^k\mid h^{k-1}))
\right),
&\text{otherwise}.
\end{cases}
\]
At $k=K$, the coefficient in this formula is
$a(\varnothing)$.
\end{enumerate}

At every active history, opting out terminates the mechanism
and assigns $P=0$ and $B=0$.

The initial pair is safe by \eqref{eq:psi}.
Rule~(i) preserves safety by its test.
Under the continuation in rule~(ii),
\[
b(h^k)\geq b(h^{k-1}),
\qquad
b(h^k)+a(\varnothing)\leq b(h^{k-1})+A_0,
\]
so that pair is also safe.
Thus every active history has a safe pair.

The bounds $u_\theta\geq m$ and
$A_0\psi'(1)\leq m/4$ imply that all displayed denominators
are at least $3m/4$. Moreover, the allocation cutoff
under rule~(ii) is at most
\[
\frac{A_0\psi'(\hat\theta^k)}
{m}
\leq\frac14,
\]
and the same bound holds immediately for rule~(iii).
Thus all allocation cutoffs lie in $[0,1/4]$.
Every inverse payment is evaluated at an index in
$[\underline d,\overline d]\subset[0,\bar v]$ and is
therefore feasible.
All tests and transition maps are Borel measurable.
Consequently, the recursion defines Borel measurable
$P,B$ on every reporting and randomization profile,
with termination no later than stage $K$.

\paragraph{Step 3:}
At any active history, a truthful report preserves the
target utility index whenever the mechanism continues
under rule~(i) or~(ii). Whenever the mechanism terminates,
including under rule~(iii) following a failed safety test,
the prescribed transfer delivers exactly the current
target utility index to a truthful buyer. Hence, by
backward induction, truthful continuation from any
active history $h^k$ delivers the constant terminal
utility index $V(\theta\mid h^k)$.

We now establish the allocation and
revenue bounds under truthful reporting. IC and IR are
verified in Step~4.

At every stage $k$ reached under truthful reporting,
the recursive updates in Step~2 give
\[
b(h^{k-1})
=\frac{\underline d+\overline d}{2}
+\left[
a(\varnothing)
-a(r^{(i-1)(n+1)+1},\ldots,r^{k-1})
\right]\psi(\theta),
\]
where $k=(i-1)(n+1)+j$.
Since $a$ takes values in $[0,A_0]$ and
$0\leq\psi(\theta)\leq1$, both candidate successor
pairs are safe by \eqref{eq:psi}.
Thus, rule~(i) never invokes rule~(iii) along
truthful histories, and
\[
0<V(\theta)
=\frac{\underline d+\overline d}{2}
+a(\varnothing)\psi(\theta)
<\overline d<\varepsilon.
\]

For $a(\varnothing)\leq A_0/2$, the probability of
allocation at any reached stage governed by rule~(ii) is
\[
\frac{[A_0-a(\varnothing)]\psi'(\theta)}
{u_\theta(\theta,1,T(\theta,V(\theta)))
-a(\varnothing)\psi'(\theta)}
\geq\frac{A_0\psi'(0)}{2M}>0.
\]
Conditional on reaching a sequence of $n$ draws,
the probability of reaching the threshold is $s_n$.
Summing the resulting geometric probabilities over
the at most $J$ sequences and ignoring allocation
at stage $K$ gives
\[
1-\E[P\mid\theta]
\leq
\frac{2M(1-s_n)}{A_0\psi'(0)}
+\left(1-\frac{A_0\psi'(0)}{2M}\right)^J.
\]
Since $a(\varnothing)\to0$ and $s_n\to1$, choose
finite $n$ and then finite $J$ such that
$a(\varnothing)\leq A_0/2$ and the right-hand side is
less than $\varepsilon/[2(1+\bar\tau)]$.
This bound is uniform in $\theta$ and implies
$\E[P\mid\theta]>1-\varepsilon$.

The truthful expected payment is
\[
\E[B\mid\theta]
=\E[P\mid\theta]T(\theta,V(\theta))
+(1-\E[P\mid\theta])T_0(V(\theta)).
\]
Monotonicity of the inverse payments,
$0\leq w(\theta)\leq\bar\tau$, and the preceding
bounds imply
\[
0\leq w(\theta)-\E[B\mid\theta]
\leq\bar\tau(1-\E[P\mid\theta])
+\sup_t[w(t)-T(t,\overline d)]
+|T_0(\overline d)|<\varepsilon.
\]
Integrating yields $0\leq R^*-R_\varepsilon<\varepsilon$.
The construction does not depend on the buyer's
type distribution $\mathcal{F}$ or actual risk and information
preferences.

\paragraph{Step 4:}
We verify by backward induction that truthful reporting
is optimal at every history, for every $U\in\Uset$ and every admissible
information preference extending $U$.

By full insurance, given any history $h^k$, reporting
truthfully from then onward yields the certain index
$V(\theta\mid h^k)$. Thus, assuming truthful reporting
at subsequent stages, each reporting decision involves
only a one-stage lottery evaluated by $U$.

First, consider rule~(i), with
$k=(i-1)(n+1)+j$. If report $\hat\theta^k$
passes the safety test, the continuation index after
draw $r^k$ is
\[
V(\hat\theta^k\mid h^{k-1})
+a(r^{k-j+1},\ldots,r^k)
[\psi(\theta)-\psi(\hat\theta^k)].
\]
The two possible indices lie in
$[\underline d,\overline d]$.
By \eqref{eq:fair} and the recursion defining $a$,
the gain from this report relative to truthful reporting
is at most
\[
\eta\bigl[a(r^{k-j+1},\ldots,r^{k-1},0)-a(r^{k-j+1},\ldots,r^{k-1},1)\bigr]
\left(\frac{\psi(\theta)-\psi(\hat\theta^k)}{2}
-|\psi(\theta)-\psi(\hat\theta^k)|\right)\leq0.
\]
If the safety test fails, rule~(iii) applies instead.

Next, consider rules~(ii) and~(iii).
On the allocation branch,
\[
B=T(\hat\theta^k,V(\hat\theta^k\mid h^{k-1})),
\]
giving type $\theta$ the index $u(\theta,1,B)$.
On the other branch, reporting truthfully at subsequent
stages yields
\[
V(\hat\theta^k\mid h^{k-1})
+a(\varnothing)[\psi(\theta)-\psi(\hat\theta^k)]
\]
under rule~(ii), and
$V(\hat\theta^k\mid h^{k-1})$ under rule~(iii).

By the allocation probabilities in Step~2, the
difference between the mean index under
$\hat\theta^k$ and the target
$V(\theta\mid h^{k-1})$ equals the probability
of allocation at the current stage multiplied by
\[
u(\theta,1,B)-u(\hat\theta^k,1,B)
-\frac{u_\theta(\hat\theta^k,1,B)}
{\psi'(\hat\theta^k)}
[\psi(\theta)-\psi(\hat\theta^k)].
\]

For $0<|\theta-\hat\theta^k|\leq\varepsilon_0$,
convexity of $\psi$ and \eqref{eq:epsilon0} bound
this expression above by
$\eta m|\theta-\hat\theta^k|/2$.
Safety and \eqref{eq:epsilon0} also ensure that
both possible indices lie in
$[\underline d,\overline d]$.
Their difference vanishes at
$\theta=\hat\theta^k$ and has derivative with
respect to $\theta$ at least
$m-A_0\psi'(1)\geq3m/4$.
Thus, their absolute difference is at least
$3m|\theta-\hat\theta^k|/4$.

Since the allocation probability is at most $1/4$,
\eqref{eq:binary} implies a risk premium of at least
$3\eta m|\theta-\hat\theta^k|/2$ times that
probability. This exceeds the possible mean gain,
so no such misreport is strictly profitable.

For $|\theta-\hat\theta^k|\geq\varepsilon_0$,
the identity
\[
\frac{\psi(\theta)-\psi(\hat\theta^k)}
{\psi'(\hat\theta^k)}
=\frac{e^{\chi(\theta-\hat\theta^k)}-1}{\chi}
\]
bounds the same expression above by
\[
\begin{cases}
(M-m)(\theta-\hat\theta^k)
-\dfrac{m\chi}{2}(\theta-\hat\theta^k)^2,
&\theta>\hat\theta^k,\\[4pt]
-m(\hat\theta^k-\theta)+\dfrac{M}{\chi},
&\theta<\hat\theta^k.
\end{cases}
\]
Both bounds are strictly negative by the choice of
$\chi$. Weak risk aversion \eqref{eq:weakRA}
therefore rules out these deviations as well.

When $\hat\theta^k=\theta$, the terminal index is
$V(\theta\mid h^{k-1})$ by full insurance.
The preceding comparisons establish that no
misreport is profitable, completing the backward
induction.

Finally, the safety conditions imply
\[
V(\theta\mid h^{k-1})
\geq b(h^{k-1})
\geq\frac{3\underline d+\overline d}{4}>0.
\]
Since opting out gives zero, IR holds at every
history where the buyer submits a report.
\end{proof}

\begin{proof}[Proof of Theorem~\ref{thm:FSE}: necessity]
Suppose Assumption~\ref{ass:Fprime} fails. Reduce $\rho$ so that
$k^*(v)=0$ for all $v\in(0,\rho)$.
Let $M\geq\max\{m,1\}$ be a uniform upper bound on
$u_\theta$, $-u_\tau$, and $-u_0'$, and reduce $\rho$
further so that $\rho<M$.

Define
\[
\widehat U(l):=\sup_{U\in\Uset}U(l).
\]
This functional is normalized, FOSD- and SOSD-monotone,
and bounded above by $\E_l[z]$.
As a supremum of continuous functions, it is Borel
measurable, so its finite recursive extension
$\widehat{\mathcal U}^R$ is well-defined.

Fix any  robustly implementable full-insurance
mechanism with horizon $K$.
At every reporting history $h^{k-1}$, robust IC implies
\[
U(l)\leq V(\theta\mid h^{k-1})
\quad\text{for every }U\in\Uset,
\]
where $l$ is the one-stage lottery induced by a current
misreport followed by truthful reports at subsequent stages,
and $V(\theta\mid h^{k-1})$ is the certain index from
reporting truthfully from that history onward.
Hence $\widehat U(l)\leq V(\theta\mid h^{k-1})$.
By backward induction and FOSD monotonicity of
$\widehat U$, replacing any future deviation by truthful
continuation weakly raises the recursively evaluated
utility. Consequently, truthful reporting is optimal
under $\widehat{\mathcal U}^R$ against arbitrary
multistage reporting deviations, including imitating
any fixed type at every stage.

We first establish a local approximation result.
For any one-stage lottery $l$ with mean $\mu$ in a
compact interval inside $(0,\rho)$ and support
diameter at most $d$, the fair lottery on
$\mu-d$ and $\mu+d$ is a mean-preserving spread of $l$.
Thus SOSD gives
\begin{equation}\label{eq:local_approx}
0\leq\mu-\widehat U(l)
\leq d\,k_d^*(\mu)=o(d),
\end{equation}
uniformly on this interval by Assumption~\ref{ass:Rprime}.
Applying this bound recursively to a depth-$K$
compound lottery $\gamma$ with terminal indices in
an interval of diameter $d$ contained in a fixed
compact subinterval of $(0,\rho)$ gives
\begin{equation}\label{eq:recursive_approx}
0\leq\E_{\bar\gamma}[z]-\widehat{\mathcal U}^R(\gamma)
\leq K\,o(d)=o(d),
\end{equation}
where $K$ is fixed as $d\downarrow0$.

We next derive the implications for information rents.
Let $V(\theta)=V(\theta\mid h^0)\geq0$ denote the
truthful terminal utility index at the initial history.
For $\theta>t$, imitation in both directions and
monotonicity imply
\begin{equation}\label{eq:Lipschitz}
0\leq V(\theta)-V(t)\leq M(\theta-t).
\end{equation}
Hence $V$ is nondecreasing and absolutely continuous.

At a differentiability point $t$ with
$0<V(t)<\rho$, consider type $\theta>t$
reporting $t$ at every stage.
The resulting terminal index lies in
$[V(t),V(t)+M(\theta-t)]$ and is at least
$V(t)+m(\theta-t)P$.
Since this deviation is unprofitable,
\eqref{eq:recursive_approx} implies
\[
V(\theta)\geq V(t)
+m(\theta-t)\E[P\mid t]-o(\theta-t).
\]
Taking $\theta\downarrow t$ yields
\begin{equation}\label{eq:envelope}
V'(t)\geq m\E[P\mid t]
\quad\text{a.e. on }\{0<V<\rho\}.
\end{equation}

Since $V$ is nonnegative and nondecreasing,
$V(\theta)=0$ implies $V(t)=0$ for every $t<\theta$.
If $\E[P\mid t]>0$ for some $t<\theta$ with
$V(\theta)=0$, type $\theta$ could report $t$ at every
stage and obtain a nonnegative terminal utility index
that is strictly positive with positive probability.
By strict FOSD, $\widehat U(l)\geq U(l)>0$ for any
$U\in\Uset$ whenever $l$ is supported on nonnegative
indices and assigns positive probability to strictly
positive indices. Applying this observation recursively,
the deviation is strictly preferred to zero under
$\widehat{\mathcal U}^R$, contradicting IC.
Thus $\E[P\mid\theta]=0$ almost everywhere on
$\{V=0\}$.

Under truthful reporting, when $P=1$, the transfer
derivative bound implies
$w(\theta)-B\geq V(\theta)/M$.
When $P=0$, it implies $-B\geq V(\theta)/M$.
Therefore,
\begin{equation}\label{eq:rev_bound}
w(\theta)-\E[B\mid\theta]
\geq(1-\E[P\mid\theta])w(\theta)
+\frac{V(\theta)}{M}.
\end{equation}

If $V(1)\geq\rho$, \eqref{eq:Lipschitz} implies
$V(\theta)\geq\rho/2$ for
$\theta\geq1-\rho/(2M)$.
The revenue shortfall is therefore at least
\[
\frac{\rho}{2M}
\left[1-\mathcal{F}\left(1-\frac{\rho}{2M}\right)\right]>0.
\]

Otherwise, \eqref{eq:envelope} and the zero-rent
argument imply
\[
V(\theta)\geq m\int_0^\theta\E[P\mid t]\,dt.
\]
By Fubini's theorem and \eqref{eq:rev_bound}, the revenue
shortfall is at least
\begin{align*}
&\int_0^1\left[
w(t)f(t)(1-\E[P\mid t])
+\frac mM(1-\mathcal{F}(t))\E[P\mid t]
\right]dt\\
&\qquad\geq
\int_0^1\min\left\{
w(t)f(t),\frac mM[1-\mathcal{F}(t)]
\right\}dt>0.
\end{align*}

Both lower bounds are strictly positive because
$w(t)>0$, $f(t)>0$ almost everywhere, and
$\mathcal{F}(t)<1$ for $0<t<1$.
Their minimum provides a strictly positive revenue
gap independent of the mechanism and its finite horizon.
\end{proof}

\section{Proofs for the Extensions}\label{app:extensions}

\begin{proof}[Proof of Theorem~\ref{thm:frames}]
For sufficiency, take the  full-insurance mechanism
constructed in the proof of Theorem~\ref{thm:FSE}.

We verify incentive compatibility by backward induction
after every framed decision history. By full insurance,
after any current report and the next random draw,
reporting truthfully at all subsequent stages yields
a certain terminal utility index. Thus,
Definition~\ref{def:framed} applies, and the current
decision is evaluated by $U_{\theta,\mathfrak d}\in\Uset$.
Since the incentive inequalities established in the
proof of Theorem~\ref{thm:FSE} hold for every $U\in\Uset$,
truthful reporting is optimal under the current
$U_{\theta,\mathfrak d}$.

Backward induction establishes stage-wise IC after
every framed decision history. Stage-wise IR follows because truthful continuation
delivers a strictly positive certain terminal utility
index, whereas opting out delivers zero, and both
continuations are one-step resolved.
The allocation, transfer, and revenue properties of
the mechanism are unchanged. This proves sufficiency.

For necessity, the class of admissible framed preferences
contains the recursive specifications $\mathcal U^R$
for every fixed $U\in\Uset$. Any mechanism implementable
under all framed specifications must therefore be
implementable under these recursive specifications.
The necessity argument of Theorem~\ref{thm:FSE}
then applies unchanged.
\end{proof}

\section{Sufficiency under Weak Risk Aversion}\label{app:weak}

\begin{proposition}[Replacing SOSD in the sufficiency results]
\label{prop:weak}
Replace SOSD by $U(l)\leq\E_l[z]$ for every
$U\in\Uset$ and $l\in\mathcal L(Z)$, maintaining
all other assumptions. Suppose
$u_{\theta\theta}(\theta,1,\tau)$ exists and is continuous.
Then Assumptions~\ref{ass:Rprime} and~\ref{ass:Fprime} imply the sufficiency conclusions
of Theorems~\ref{thm:FSE} and~\ref{thm:frames}.
\end{proposition}

\begin{proof}
Assumptions~\ref{ass:Rprime} and~\ref{ass:Fprime} imply the uniform fair-risk inequality
\eqref{eq:fair} without SOSD. In the construction in the proof of 
Theorem~\ref{thm:FSE}, choose $\chi$ such that
\[
\chi>\max\left\{
\frac{2M}{m\varepsilon_0},
\sup_{\theta,\tau}
\frac{u_{\theta\theta}(\theta,1,\tau)}
     {u_\theta(\theta,1,\tau)}
\right\}.
\]
The supremum is finite by continuity and $u_\theta\geq m>0$.

Since $\psi''/\psi'=\chi$, the ratio
$u_\theta(\theta,1,\tau)/\psi'(\theta)$ is decreasing
in $\theta$ for every fixed $\tau$. Consequently,
\[
u(\theta,1,\tau)-u(\hat\theta^k,1,\tau)
\leq
\frac{u_\theta(\hat\theta^k,1,\tau)}
{\psi'(\hat\theta^k)}
[\psi(\theta)-\psi(\hat\theta^k)].
\]
Thus, under rules (ii) and (iii) in the proof of Theorem~\ref{thm:FSE},
the mean terminal index from any misreport, followed by
truthful reports at subsequent stages, is no greater
than $V(\theta\mid h^{k-1})$. Weak risk aversion therefore
establishes IC without \eqref{eq:binary}.

Under rule (i), the two outcomes are equally likely,
so the IC argument using \eqref{eq:fair} remains valid.
All other arguments establishing full insurance, IR,
allocation, and revenue are unchanged.

Since these incentive inequalities hold for every
$U\in\Uset$, they also establish IC under every
admissible framed specification by the same backward
induction as in Theorem~\ref{thm:frames}.
\end{proof}

\paragraph{Biseparable preferences.}
Under the assumptions of Proposition~\ref{prop:weak}
on winning utility, our sufficiency argument also
applies to the biseparable preferences studied in
Section~6.1.2 of \citet*{AhnZhangZhang2025}. In their formulation,
probability weighting is applied directly to the
deterministic utility index, which may be nonlinear
in transfers. Thus, for any family $\Pi$ of weighting
functions satisfying $\pi(p)<p$ for all $p\in(0,1)$
and $\sup_{\pi\in\Pi}\pi(1/2)<1/2$, weak risk aversion
holds for binary lotteries and
\[
 k_h^*(z)=1-2\sup_{\pi\in\Pi}\pi(1/2)>0.
\]
The proof of Proposition~\ref{prop:weak} therefore applies,
since it requires weak risk aversion only for binary
lotteries and does not require differentiability of $u_0$.

\paragraph{Why necessity fails under weak risk aversion.}

We provide a counterexample that replaces SOSD with weak risk
aversion while retaining all other maintained assumptions.
It shows that robust full-surplus extraction can be achieved
even when Assumption~\ref{ass:Fprime} fails. The reason is that Assumption~\ref{ass:Fprime} concerns only symmetric binary risks with equal probabilities. Under SOSD, the risk premium of a sufficiently small binary lottery with a fixed interior mean is bounded above by that of a fair lottery with the same mean and twice the support diameter, as in \eqref{eq:local_approx}. Under weak risk aversion, this comparison need not hold: unequal probabilities may generate first-order risk premiums
even when fair risks do not.

\begin{example}
\label{ex:weak_counter}
Let $u(\theta,\alpha,\tau)=\theta\alpha-\tau$ and take
$\bar\tau=2$. Let $\Uset$ consist of a single
linear-index rank-dependent preference with
weighting function
\begin{equation}\label{eq:counter_g}
g(p)=p-p(1-p)(p-1/2)^2.
\end{equation}
This preference is continuous, strictly FOSD-monotone,
and weakly risk averse. It satisfies Assumption~\ref{ass:Rprime}
but not Assumption~\ref{ass:Fprime}. Nevertheless, robust
full-surplus extraction by full-insurance mechanisms
is possible.
\end{example}

\begin{proof}
The weighting function satisfies $g(0)=0$, $g(1)=1$,
$g(p)\leq p$, and $g'(p)\geq3/4$.
Hence the preference is continuous, strictly FOSD-monotone,
and weakly risk averse. Since $g(1/2)=1/2$, we have
$k_h^*(z)=0$, so Assumption~\ref{ass:Rprime} holds but Assumption~\ref{ass:Fprime} fails.
However,
\[
g(1/4)=61/256<1/4.
\]

We modify the construction of Theorem~\ref{thm:FSE}.
Set $\psi(\theta)=\theta$ and choose
$0<\underline d<\overline d<1$ arbitrarily close to zero,
with $0<A_0<\min\{(\overline d-\underline d)/4,1/4\}$.
In each sequence of $n$ binary draws, let
$r^k<1/4$ denote heads and $r^k\geq1/4$ tails.
Define the function $a$ as in Step~1 of Theorem~\ref{thm:FSE},
but set its terminal value equal to $A_0$ when the
number of heads is at least $\lceil125n/512\rceil$,
and zero otherwise. At preceding histories, define
\[
a(r^1,\ldots,r^k)
=\frac{195}{256}a(r^1,\ldots,r^k,1)
+\frac{61}{256}a(r^1,\ldots,r^k,0).
\]
Retain the safety conditions and the allocation and transfer
rules from Step~2 of Theorem~\ref{thm:FSE}, with these
modifications.

We verify IC under the modified construction.
Since $u_\theta=\psi'=1$, the allocation probabilities
in rules (ii) and (iii) make the mean terminal utility
index from any report $\hat\theta^k$, followed by truthful
reports at subsequent stages, equal to
$V(\theta\mid h^{k-1})$. Weak risk aversion therefore
establishes IC under these rules.

Under rule (i), the coefficient following heads is weakly
greater than that following tails. If
$\theta\geq\hat\theta^k$, the higher continuation index
occurs following heads. Rank-dependent utility assigns
this outcome weight $g(1/4)=61/256$, so the recursion
defining $a$ implies that the buyer's utility equals
$V(\theta\mid h^{k-1})$.
If $\theta<\hat\theta^k$, weak risk aversion bounds
the buyer's utility by the mean index, which is no
greater than $V(\theta\mid h^{k-1})$ because
$1/4>61/256$.
Reports failing the safety test are covered by rule (iii).
Thus the same backward induction establishes IC at every
reporting history. Full insurance and IR follow from
the unchanged continuation and terminal rules.

Since
\[
\frac{61}{256}<\frac{125}{512}<\frac14,
\]
the law of large numbers gives
$a(\varnothing)\to0$ and $s_n\to1$ as $n\to\infty$.
For $a(\varnothing)\leq A_0/2$, the allocation probability
at each reached stage governed by rule (ii) is at least
$A_0/2$. As in Theorem~\ref{thm:FSE}, sufficiently large
finite $n$ and $J$ make $\E[P\mid\theta]$ arbitrarily
close to one, uniformly in $\theta$.

The initial truthful utility index is
\[
V(\theta)=\frac{\underline d+\overline d}{2}
+a(\varnothing)\theta.
\]
Since $w(\theta)=\theta$, full insurance implies
\[
w(\theta)-\E[B\mid\theta]
=\theta(1-\E[P\mid\theta])
+\frac{\underline d+\overline d}{2}
+a(\varnothing)\theta.
\]
Choosing the interval sufficiently close to zero,
followed by finite $n$ and $J$, makes this difference
arbitrarily small uniformly in $\theta$.
All transfers remain within $[-2,2]$.

The incentive comparisons depend only on the one-stage
preference. Hence the same mechanism works under every
admissible information preference, including all framed
specifications satisfying Definition~\ref{def:framed}.
This establishes robust full-surplus extraction.
\end{proof}

\section{Verification of the Preference Examples}\label{app:examples}

\subsection{Binary-separable preferences and familiar examples}

\begin{proof}[Verification of \eqref{eq:binary_k}]
Fix a compact interval contained in $\operatorname{int} Z$.
Uniformly for $z$ in this interval, differentiability
and positivity of $v'$ give
\[
 (1-g(1/2))v(z-h)+g(1/2)v(z+h)
 =v(z)+(2g(1/2)-1)v'(z)h+o(h).
\]
Applying the locally Lipschitz inverse of $v$ yields
$U(\tfrac12\delta_{z-h}+\tfrac12\delta_{z+h})
=z+(2g(1/2)-1)h+o(h)$, uniformly on this interval.

Under SOSD, $g(p)\leq p$. Suppose that $g(1/2)=1/2$.
For fixed $p\in(0,1)$, the binary lottery on $z,z+t$ with upper
probability $p$ is less dispersed, in the convex order, than the
fair lottery on $z+pt-t,z+pt+t$. SOSD bounds the former's risk
premium above by that of the latter, which is $o(t)$ uniformly on a
small compact neighborhood of $z$. But the former's risk premium is
$(p-g(p))t+o(t)$. Hence $g(p)=p$ for every $p$, proving that
nonidentity weighting implies $g(1/2)<1/2$.
\end{proof}

\begin{proof}[Dominance properties of the familiar examples]
For rank-dependent utility, convex $g$ makes
$H(t)=1-g(1-t)$ concave. The distorted expectation of $v(X)$ is then a
mixture of lower-tail quantile averages and respects the
increasing-concave order. Concavity and monotonicity of $v$ transfer
this property to lotteries over $X$. Strictly increasing $g,v$
give strict FOSD, and continuity follows from the quantile
representation on the compact domain.

For disappointment aversion, the defining equation for $c$ has a
unique solution. For fixed $c$, the function
\[
 x\longmapsto v(x)-\beta[v(c)-v(x)]_+
\]
is strictly increasing and concave. Comparing expectations at the
original root proves strict FOSD and SOSD; solving the binary case
gives $g(p)=p/[1+\beta(1-p)]$.

For mean--absolute-deviation preferences, since
$\E[|Y-\E[Y]|]=2\E[(\E[Y]-Y)_+]$, the increasing-concave order
$X\succeq_{\rm icv}Y$ implies
\[
\begin{aligned}
&\bigl(\E[X]-\kappa\E[|X-\E[X]|]\bigr)
-\bigl(\E[Y]-\kappa\E[|Y-\E[Y]|]\bigr)\\
&\qquad\geq(1-2\kappa)(\E[X]-\E[Y])\geq0.
\end{aligned}
\]
To see the first inequality, apply the stop-loss characterization
$\E[(t-X)_+]\leq\E[(t-Y)_+]$ at $t=\E[X]$ and use the
$1$-Lipschitz property of $(t-y)_+$ in $t$.
The inequality is strict when $X$ strictly FOSD-dominates $Y$.
If $v$ is increasing and concave, then
$X\succeq_{\rm icv}Y$ implies
$v(X)\succeq_{\rm icv}v(Y)$, so
$v^{-1}\bigl(\E[v(X)]-\kappa\E[|v(X)-\E[v(X)]|]\bigr)$
has the required dominance properties. For binary $x<y$,
\[
 \E[|v(X)-\E[v(X)]|]=2p(1-p)[v(y)-v(x)],
\]
which gives $g(p)=p-2\kappa p(1-p)$. In particular, for a fair
lottery centered at $z$,
\[
 U\!\left(\tfrac12\delta_{z-h}+\tfrac12\delta_{z+h}\right)
 =z-\kappa h+o(h)
\]
locally uniformly on compact subsets of $\operatorname{int}Z$.
\end{proof}

\begin{proof}[Verification of the cautious expected utility examples]
For the fair binary lottery,
\[
k_h(z)=\sup_{v\in\mathcal W}
\frac{z-v^{-1}((v(z-h)+v(z+h))/2)}{h}.
\]
For a finite family of concave $C^1$ indices with strictly
positive derivatives, the single-index estimate applies
uniformly, and $k_h\to0$ locally uniformly. The same conclusion
holds for infinite families with uniformly positive normalized
marginal utility and equicontinuous derivatives on each enlarged
compact interval. Uniform bounds on local Arrow--Pratt
coefficients supply one sufficient version of this requirement.

For the positive example, take $0<\sigma<1$ and
$v_t(x)=x-(1-\sigma)(x-t)_+$. For a lottery $l$, let $c$ solve
\[
 \sigma\E_l[(z-c)_+]=\E_l[(c-z)_+].
\]
Every increasing function with slopes in $[\sigma,1]$ satisfies
\[
 \E_l[v(z)-v(c)]
 \geq \sigma\E_l[(z-c)_+]-\E_l[(c-z)_+]=0.
\]
Hence every constituent certainty equivalent is at least $c$;
$v_c$ attains equality. Thus the cautious envelope is $c$.
For the fair binary lottery on $z-h,z+h$, the equation gives
$c=z-(1-\sigma)h/(1+\sigma)$, proving the formula for $k_h$.

Each constituent index is increasing and concave, so the envelope
respects SOSD. The common slope lower bound $\sigma$ gives strict FOSD,
and the common inverse slope bound gives continuity. Finally, the
smooth indices
\[
 v_{t,\varepsilon}(x)
 =x-(1-\sigma)\varepsilon
 \log(1+\exp((x-t)/\varepsilon)),\qquad \varepsilon>0,
\]
have slopes in $[\sigma,1]$ and converge uniformly to $v_t$ as
$\varepsilon\downarrow0$. Their cautious envelope is the same, although the
family's derivatives are not equicontinuous.
\end{proof}

\subsection{Expected utility and second-order non-EU preferences}

For risk-averse EU with a concave, strictly increasing $C^1$
Bernoulli index, local uniform convergence gives $k\equiv0$.
More generally, if $v$ is continuous, strictly increasing, and
concave, its one-sided derivatives $v'_-(z)\geq v'_+(z)>0$
at an interior point satisfy
\[
 k(z)=\frac{v'_-(z)-v'_+(z)}{2v'_-(z)}.
\]
Since the differentiability points of a concave index are dense,
continuity of $k$ forces $k\equiv0$ wherever
Assumption~\ref{ass:R} holds.
Thus no single risk-averse EU index can satisfy both
Assumptions~\ref{ass:R} and~\ref{ass:F}.

For the mean--variance example, let
$0<c<1/[2(\overline z-\underline z)]$. The identity
\[
 \E[X]-c\Var(X)
 =\max_{t\in Z}\E[X-c(X-t)^2]
\]
shows SOSD and strict FOSD: every function inside the maximum
is increasing and concave, with slope at least
$1-2c(\overline z-\underline z)>0$.
The normalized fair-risk premium is $k_h(z)=ch\to0$.

\subsection{Comparison with uniform non-quasi-concavity}
\label{app:NQC}

The disappointment aversion model in \cite{gul1991} violates NQC because its defining
equation is affine in the lottery distribution at any fixed
certainty equivalent $c$. Thus, if two lotteries have the same
certainty equivalent, all their mixtures have that equivalent.

Conversely, take a compact interval $Z$ and
choose $0<c<1/(3\sqrt{\overline z-\underline z})$. Define
\[
 U(l)=\E_l[X]-c\E_l[|X-X'|^{3/2}],
\]
where $X,X'$ are independent draws from $l$. This preference is
continuous, normalized, strictly FOSD-monotone, and SOSD-monotone.
Indeed, under an ordered coupling $X\geq Y$ and an independent
copy $(X',Y')$, the inequality
\[
 \left|\E[|X-X'|^{3/2}]-\E[|Y-Y'|^{3/2}]\right|
 \leq3\sqrt{\overline z-\underline z}\,\E[|X-Y|]
\]
proves strict FOSD for the stated bound on $c$. The dispersion
term increases under mean-preserving spreads by conditional Jensen;
combined with FOSD, this gives SOSD.

Moreover, the kernel $|x-y|^{3/2}$ is of strict negative type.
Indeed, the identity
$|x-y|^{3/2}=C\int_0^\infty[1-\cos(t(x-y))]t^{-5/2}\,dt$
for some $C>0$ implies that, for distinct $l,l'$ and
$\lambda\in(0,1)$,
\[
 \begin{aligned}
 &\E_{\lambda l+(1-\lambda)l'}[|X-X'|^{3/2}]
 -\lambda\E_l[|X-X'|^{3/2}]
 -(1-\lambda)\E_{l'}[|X-X'|^{3/2}]\\
 &\qquad=C\lambda(1-\lambda)
 \int_0^\infty|\varphi_l(t)-\varphi_{l'}(t)|^2t^{-5/2}\,dt>0,
 \end{aligned}
\]
where $\varphi_l,\varphi_{l'}$ are characteristic functions.
Hence $U$ is strictly convex in lottery distributions, so NQC
holds. But for the fair lottery on $z-h,z+h$,
\[
 k_h(z)=c\sqrt{2h}\longrightarrow0
\]
uniformly in $z$. Thus Assumption~\ref{ass:R} holds
and Assumption~\ref{ass:F} fails.

\section{Narrow Bracketing with News Utility}
\label{app:narrow}

We use \citet[Definition~1]{KoszegiRabin2009} with pure plans.
The buyer knows $\theta$ when planning and acts before any
public draw. Holding the inherited forecast $F$ fixed, he
chooses after each action and draw a credible continuation
maximizing $J+N(H\mid F)$, where $H$ is the new forecast
and $J$ is expected material utility plus expected news in
later periods. He chooses the action maximizing the expectation
of this value. A plan is credible if it passes both tests at
the forecast it induces. A preferred personal equilibrium
maximizes expected payoff among credible plans, each
evaluated at its own initial forecast.


\paragraph{Construction.}
For expositional clarity, we describe the mechanism
in indirect form: the buyer first chooses a menu
and subsequently chooses a contract.
Menu choices, contract choices, and withdrawal
decisions can equivalently be encoded through
reports in the direct-mechanism framework.

Fix $\varepsilon>0$. Choose $h>0$ with
$1/(8h)\in\mathbb N$ and $128h\leq1/64$,
and set $n=128/h$.
Choose $0<e<\min\{1/16,\varepsilon/3\}$ and define
\[
v_L(t)=e+e(1-e)t.
\]

In period $1$, the buyer chooses a menu indexed by
$\hat\theta\in[0,1]$, or declines to participate
and receives $(0,0)$. After choosing a menu,
the buyer may withdraw to $(0,0)$ in any
subsequent period.

Following the menu choice in period $1$, the buyer
makes no further decisions in periods $2,\ldots,n+1$,
apart from the option to withdraw. In each period
$k=2,\ldots,n+1$, the seller makes an independent
public draw $r^k$, uniformly distributed on $[0,1]$.
Starting from two values $9/8$ and $25/8$,
both increase by $h$ if $r^k>1/2$ and decrease
by $h$ otherwise. The adjustments stop once the
smaller value reaches $1$ or $5/4$, or after $n$
draws, whichever comes first. The resulting two
adjusted values will be used to determine the contracts
offered later.

In period $n+2$, the buyer chooses between two
contracts from the menu indexed by $\hat\theta$. Recall that $\alpha\in\{0,1\}$ denotes allocation
and $\tau$ is the payment from the buyer to the seller.
\[
\begin{aligned}
L:\quad&
\Pr(\alpha=1)=1-e,\qquad
\tau=\hat\theta\alpha-v_L(\hat\theta);\\
A:\quad&
\alpha=1,\qquad
-\tau\text{ equals either of the two adjusted values,
each with probability }1/2.
\end{aligned}
\]

If the buyer chooses $L$, the allocation and transfer
are determined by a final public draw in period $K-1$,
with no further randomization or information disclosure
before then. The value of $K$ will be determined below.

Under contract $A$, subsequent public draws determine which
of the two possible transfers is realized.
Let $\E_A[-\tau]$ denote the expected monetary
receipt under $A$, conditional on the preceding
public draws, equal to the average of the two
possible values of $-\tau$.
We construct the subsequent randomizations to
generate an expected news-utility loss of
\[
C=\frac32\left(\hat\theta+\E_A[-\tau]\right)
-e-\frac12v_L(\hat\theta).
\tag{E.1}
\]

In period $n+3$, a public draw changes the
posterior probability of the higher value of
$-\tau$ to $3/8$ or $5/8$, each with probability
$1/2$. This generates an expected news-utility
loss of $1/16$. The required remaining losses are
\[
C_\pm=C\pm\frac38-\frac1{16},
\tag{E.2}
\]
where the positive sign corresponds to posterior
probability $5/8$.

One way to resolve the remaining uncertainty is
to use the next public draw to select the higher
value of $-\tau$ with probability equal to the
current posterior. This generates an expected
news-utility loss of $15/64<C_\pm$.

Alternatively, choose $d>0$ with
$1/(512d)\in\mathbb N$ and let successive public
draws increase or decrease the posterior by $d$
with equal probability. The adjustments stop upon
reaching either boundary of the interval of radius
$1/512$ around the starting posterior, or after
\[
\left\lceil
\frac{2(C_\pm-15/64+1/256)}{d}
\right\rceil
\]
draws, whichever comes first. The next public
draw resolves the remaining uncertainty according
to the final posterior.

As $d\downarrow0$, the probability of reaching a
boundary converges to zero. Thus, for sufficiently
small $d$, this procedure generates an expected
news-utility loss strictly above $C_\pm$, uniformly
over the targets. Since $C_\pm$ lies in a fixed
compact subinterval of $(2,6)$, the procedure has
a common finite deadline independent of $e$.

In period $n+4$, an independent public draw selects
between the two procedures with probabilities chosen
so that the expected remaining news-utility loss
equals $C_\pm$. The selection does not change the
posterior probability of either transfer.

Since $C_\pm<6$, gradual resolution requires at
most $\lceil12/d\rceil$ posterior adjustments.
Set
\[
K=n+6+\left\lceil\frac{12}{d}\right\rceil.
\]
All uncertainty under $A$ is then resolved by
period $K-1$. Under $L$, the allocation and transfer
are determined by a single public draw in period
$K-1$. The buyer may withdraw after the final
revelation. Otherwise, allocation and transfers
occur in period $K$. All transfers lie in $[-4,1]$,
within the fixed cap $\bar\tau=4$.

\paragraph{Full surplus.}
Suppose the type $\theta$ buyer chooses the menu indexed by
$\hat\theta=\theta$, subsequently chooses contract
$L$, and never withdraws. Then
\[
\alpha=\mathbf1\{r^{K-1}<1-e\},
\qquad
\tau=\theta\alpha-v_L(\theta).
\]
His terminal material utility is therefore always
$\theta\alpha-\tau=v_L(\theta)$.
All preceding public draws are uninformative about
the outcome under this strategy.
The final randomization generates an expected
news-utility loss of $e(1-e)\theta$.

Accounting for this loss, the buyer's ex ante
payoff is
\[
v_L(\theta)-e(1-e)\theta=e>0.
\]

The seller's expected revenue satisfies
\[
\begin{aligned}
0\leq R^*-\E[\tau]
&=e+\bigl[e+e(1-e)\bigr]
\int_0^1\theta\,d\mathcal{F}(\theta)\\
&\leq3e<\varepsilon.
\end{aligned}
\]
Thus, the prescribed strategy yields approximate
full-surplus extraction. It remains to verify
that this strategy is supported in equilibrium.

\paragraph{Incentive verification.}
We verify that a buyer of type $\theta$ finds it optimal to
choose the menu indexed by $\hat\theta=\theta$,
subsequently choose contract $L$, and never withdraw.
We proceed backward. Write $m(H)$ for the sum of the two forecast means.
Superadditivity of $\mu$ and $\mu(x)\leq x/2$ give
\[
 N(H\mid F)-N(G\mid F)\geq N(H\mid G),\qquad
 N(H\mid G)\leq\tfrac12[m(H)-m(G)].
\]
The second inequality binds when $H$ dominates $G$
quantile by quantile in both dimensions.

After choosing contract $L$, the buyer makes no
further decisions except whether to continue or
withdraw. For arbitrary $\theta$ and $\hat\theta$,
the quantile formula gives a continuation-payoff
bound separately convex in the probabilities of
accepting the two allocation outcomes. It therefore
suffices to check the four possibilities of accepting
both outcomes, either one, or neither. When
$\theta\leq\hat\theta$, every such plan gives payoff
at most $e$ and expected material payoff at most
$v_L(\theta)$. When $\theta\geq\hat\theta$,
accepting both outcomes maximizes the corresponding
bound, also after adding half the expected material
payoff.

In particular, when $\hat\theta=\theta$, accepting either
outcome in period $K$ gives $v_L(\theta)>0$ at its own
forecast, while withdrawal gives at most $-v_L(\theta)/2$.
In period $K-1$, given the forecast of completing $L$,
planning to accept after a win gives
$v_L(\theta)-e\theta/2>0$ including current news, whereas
planning to withdraw gives at most $-v_L(\theta)/2$.
After a loss, acceptance increases monetary consumption
without affecting goods consumption. Thus, planning to
accept is optimal after either realization.
Before the draw, continuing gives $e>0$.
At earlier dates after choosing $L$, every alternative
continuation satisfies $J\leq e$ and
$m(H)\leq v_L(\theta)=m(F)$, so $J+N(H\mid F)\leq e$.

Next, suppose the buyer chooses $A$ and $\theta\geq\hat\theta$.
We proceed backward from the strictly positive final receipt.
If all credible continuations after the current draw
complete $A$, the current news advantage over withdrawal
is at least half the conditional material mean at any
inherited forecast. Hence only expected news losses
after the current period need to be deducted.
Just before the first posterior update, the payoff
advantage is therefore at least
\[
\frac32\left(\theta+\E_A[-\tau]\right)-(C-1/16)
=\frac32(\theta-\hat\theta)
+e+\frac12v_L(\hat\theta)+\frac1{16}.
\]
Immediately after the update, the same bound follows
from $C_\pm$ and the change of $\pm1/4$ in the
conditional monetary mean.

At subsequent periods, the remaining expected
news-utility loss is at most $C_\pm+1/128$,
and the conditional monetary mean changes by
at most $1/256$. Indeed, the remaining loss
is bounded by
\[
\frac{d}{2}
\left\lceil
\frac{2(C_\pm-15/64+1/256)}{d}
\right\rceil
+\frac{15}{64}+\frac1{512}
<C_\pm+\frac1{128}
\]
for sufficiently small $d$.
These changes reduce the preceding bound by
at most $1/128+3/512<1/16$.
Once the transfer is resolved, both consumption
dimensions are nonnegative. Hence completing $A$
is optimal after every subsequent history
for $\theta\geq\hat\theta$.

For $\theta<\hat\theta$, completing $A$ need not
be optimal. We therefore allow arbitrary subsequent
withdrawal decisions. Withdrawal assigns $(0,0)$,
while completing $A$ gives material utility at most
$5$. Moreover, since $\mu(x)=3x/4-|x|/4$,
the expected news utility from subsequent forecast
revisions is nonpositive under any continuation
strategy evaluated at its own consistent forecasts.
Thus, excluding news generated by the contract
choice, the continuation payoff is at most
$5\Pr\{\tau\leq-1\}$.

In period $n+2$, we compare the two contracts. 
By (E.1), a buyer with $\theta=\hat\theta$
is indifferent between completing $L$ and $A$,
including the news generated by the contract choice,
under the prescribed forecast. More generally,
for $\theta>\hat\theta$, the preceding bounds imply that choosing $A$ gives a payoff advantage over any continuation plan under $L$
of at least
\[
\left(2e-\frac{e^2}{2}\right)
(\theta-\hat\theta)>0.
\]
Thus, choosing $L$ is optimal when
$\theta=\hat\theta$, whereas $A$ is strictly
preferred when $\theta>\hat\theta$.

For $\theta<\hat\theta$, the buyer may prefer
either contract or withdrawal. We account for
all these possibilities when verifying the initial
menu choice below.

In periods $2,\ldots,n+1$, following a truthful report,
the prescribed forecast remains unchanged. After each draw,
by superadditivity, successive forecast revisions through
period $n+2$ yield no more news utility than a single
revision to the same post-choice forecast. Thus, the
preceding contract comparison implies that no credible
continuation yields more than $e$, which the prescribed
plan attains. Earlier withdrawal yields at most zero.\footnote{For any fixed report, existence follows by
backward induction on compact sets of credible $(H,J)$
pairs. By superadditivity, a plan without a current draw
that is optimal at some $F$ is optimal at its own forecast.
Otherwise, the sole action involving a draw is always
optimal. Kakutani's theorem then applies to the
correspondence mapping $F$ to the average forecasts of
optimal continuations on the product of marginal simplices.
The public draw permits mixing within each branch, ensuring
convexity, while continuity and finite support ensure a
closed graph and preserve compactness.}



Finally, consider the menu choice in period $1$.
Under any menu choice and subsequent continuation
strategy, $\tau\leq-1$ occurs only when $A$ is
completed. On this event, the realized transfer
identifies the total adjustment generated by
$r^2,\ldots,r^{n+1}$. Conditional on each preceding history, the sum of
the remaining adjustments, defined to be zero outside
$\{\tau\leq-1\}$, is a $1$-Lipschitz function of $-\tau$.
Applying the quantile formula, multiplying by
the sign of each adjustment, and summing gives
\[
\E\sum_{k=2}^{n+1}\int_0^1
\left|F_{G_k^m}^{-1}(s)
-F_{G_{k-1}^m}^{-1}(s)\right|\,ds
\geq64\Pr\{\tau\leq-1\}.
\]
Indeed, each integral is at least the change in the
conditional expectation of this function multiplied
by the sign of the current adjustment (zero after
stopping). The pre-draw term drops out in expectation
because the sign has conditional mean zero.
On $\{\tau\leq-1\}$, multiplying each adjustment by
the sum of the adjustments from that period onward
counts each square and each distinct cross product
once. Thus the lower bound is $1/(2h)$ times the
expectation of the squared total adjustment plus
the sum of squared individual adjustments, both
multiplied by $\mathbf1_{\{\tau\leq-1\}}$.
On this event, the two terms together are at least
$128h$: either the adjustments reach a
boundary, giving squared total adjustment
$1/64\geq128h$, or all $n$ adjustments occur,
giving $nh^2=128h$.
Since $\mu(x)=3x/4-|x|/4$, the resulting
expected news-utility loss is at least
$16\Pr\{\tau\leq-1\}$.

The preceding contract comparisons imply that,
under sequentially optimal continuation, the payoff
without completing $A$ is at most $e$, and expected
material payoff is at most $v_L(\theta)$.
Completing $A$ can increase either bound by at
most $5\Pr\{\tau\leq-1\}$, since
$\theta\alpha-\tau\leq5$.
Subtracting the preceding news-utility loss,
the payoff from period $2$ onward is at most
$e-11\Pr\{\tau\leq-1\}$, while expected
material payoff is at most
$v_L(\theta)+5\Pr\{\tau\leq-1\}$.

Since $\mu(x)\leq x/2$, the initial news gain
relative to truthful menu choice is at most
$\frac52\Pr\{\tau\leq-1\}$.
Thus any initial deviation yields payoff at most
\[
e-\frac{17}{2}\Pr\{\tau\leq-1\}\leq e.
\]
This bound applies to every credible continuation,
including a change of plan following a truthful report.
Declining participation gives at most $-v_L(\theta)/2$.
Thus, the proposed plan is credible in period $1$. 
At a plan's own consistent initial forecast,
expected initial news is nonpositive, so its
payoff is also at most
$e-11\Pr\{\tau\leq-1\}\leq e$.
Choosing the menu $\hat\theta=\theta$, followed
by contract $L$ and no withdrawal, attains
$e>0$ and is therefore supported in a
preferred personal equilibrium. Together with
the revenue calculation, this establishes
approximate full-surplus extraction.

\bibliographystyle{ecta}
\bibliography{IIP_revised}

\begin{thebibliography}{28}
\newcommand{\enquote}[1]{``#1''}
\expandafter\ifx\csname natexlab\endcsname\relax\def\natexlab#1{#1}\fi

\bibitem[\protect\citeauthoryear{Ahn, Zhang, and Zhang}{Ahn
  et~al.}{2026}]{AhnZhangZhang2025}
\textsc{Ahn, D., M.~Zhang, and M.~Zhang} (2026): \enquote{Mechanism Design
  Beyond Expected Utility: Dynamic (In)Consistency and Full Surplus
  Extraction,} Working Paper.

\bibitem[\protect\citeauthoryear{Barseghyan, Molinari, O'Donoghue, and
  Teitelbaum}{Barseghyan et~al.}{2013}]{BarseghyanEtAl2013}
\textsc{Barseghyan, L., F.~Molinari, T.~O'Donoghue, and J.~C. Teitelbaum}
  (2013): \enquote{The Nature of Risk Preferences: Evidence from Insurance
  Choices,} \emph{American Economic Review}, 103, 2499--2529.

\bibitem[\protect\citeauthoryear{Blavatskyy}{Blavatskyy}{2010}]{blavatskyy2010}
\textsc{Blavatskyy, P.~R.} (2010): \enquote{Modifying the Mean-Variance
  Approach to Avoid Violations of Stochastic Dominance,} \emph{Management
  Science}, 56, 2050--2057.

\bibitem[\protect\citeauthoryear{Cerreia-Vioglio, Dillenberger, and
  Ortoleva}{Cerreia-Vioglio
  et~al.}{2015}]{CerreiaVioglioDillenbergerOrtoleva2015}
\textsc{Cerreia-Vioglio, S., D.~Dillenberger, and P.~Ortoleva} (2015):
  \enquote{Cautious Expected Utility and the Certainty Effect,}
  \emph{Econometrica}, 83, 693--728.

\bibitem[\protect\citeauthoryear{Dillenberger}{Dillenberger}{2010}]{Dillenberger2010}
\textsc{Dillenberger, D.} (2010): \enquote{Preferences for One-Shot Resolution
  of Uncertainty and {Allais}-Type Behavior,} \emph{Econometrica}, 78,
  1973--2004.

\bibitem[\protect\citeauthoryear{Dillenberger and Raymond}{Dillenberger and
  Raymond}{2020}]{DillenbergerRaymond20}
\textsc{Dillenberger, D. and C.~Raymond} (2020):
  \enquote{{Additive-Belief-Based Preferences},} Working Paper.

\bibitem[\protect\citeauthoryear{Epstein and Zin}{Epstein and
  Zin}{1990}]{EpsteinZin1990}
\textsc{Epstein, L.~G. and S.~E. Zin} (1990): \enquote{First-Order Risk
  Aversion and the Equity Premium Puzzle,} \emph{Journal of Monetary
  Economics}, 26, 387--407.

\bibitem[\protect\citeauthoryear{Ghirardato and Marinacci}{Ghirardato and
  Marinacci}{2001}]{GhirardatoMarinacci2001}
\textsc{Ghirardato, P. and M.~Marinacci} (2001): \enquote{Risk, Ambiguity, and
  the Separation of Utility and Beliefs,} \emph{Mathematics of Operations
  Research}, 26, 864--890.

\bibitem[\protect\citeauthoryear{Gul}{Gul}{1991}]{gul1991}
\textsc{Gul, F.} (1991): \enquote{A Theory of Disappointment Aversion,}
  \emph{Econometrica}, 59, 667--686.

\bibitem[\protect\citeauthoryear{Karni and Schmeidler}{Karni and
  Schmeidler}{1991}]{Karni1991}
\textsc{Karni, E. and D.~Schmeidler} (1991): \enquote{Atemporal Dynamic
  Consistency and Expected Utility Theory,} \emph{Journal of Economic Theory},
  54, 401--408.

\bibitem[\protect\citeauthoryear{K{\H{o}}szegi and Rabin}{K{\H{o}}szegi and
  Rabin}{2006}]{KoszegiRabin2006}
\textsc{K{\H{o}}szegi, B. and M.~Rabin} (2006): \enquote{A Model of
  Reference-Dependent Preferences,} \emph{The Quarterly Journal of Economics},
  121, 1133--1165.

\bibitem[\protect\citeauthoryear{K{\H{o}}szegi and Rabin}{K{\H{o}}szegi and
  Rabin}{2009}]{KoszegiRabin2009}
---\hspace{-.1pt}---\hspace{-.1pt}--- (2009): \enquote{Reference-Dependent
  Consumption Plans,} \emph{American Economic Review}, 99, 909--936.

\bibitem[\protect\citeauthoryear{Loomes and Segal}{Loomes and
  Segal}{1994}]{LoomesSegal1994}
\textsc{Loomes, G. and U.~Segal} (1994): \enquote{Observing Different Orders of
  Risk Aversion,} \emph{Journal of Risk and Uncertainty}, 9, 239--256.

\bibitem[\protect\citeauthoryear{Machina}{Machina}{1989}]{Machina1989}
\textsc{Machina, M.~J.} (1989): \enquote{Dynamic Consistency and Non-Expected
  Utility Models of Choice Under Uncertainty,} \emph{Journal of Economic
  Literature}, 27, 1622--1668.

\bibitem[\protect\citeauthoryear{Ostrizek and Shishkin}{Ostrizek and
  Shishkin}{2023}]{ostrizek2023screening}
\textsc{Ostrizek, F. and D.~Shishkin} (2023): \enquote{Screening with Frames:
  Implementation in Extensive Form,} \emph{The Review of Economic Studies}, 90,
  2042--2082.

\bibitem[\protect\citeauthoryear{Post, van~den Assem, Baltussen, and
  Thaler}{Post et~al.}{2008}]{PostEtAl2008}
\textsc{Post, T., M.~J. van~den Assem, G.~Baltussen, and R.~H. Thaler} (2008):
  \enquote{{Deal or No Deal?} {Decision} Making under Risk in a Large-Payoff
  Game Show,} \emph{American Economic Review}, 98, 38--71.

\bibitem[\protect\citeauthoryear{Quiggin}{Quiggin}{1982}]{QUIGGIN1982323}
\textsc{Quiggin, J.} (1982): \enquote{A theory of anticipated utility,}
  \emph{Journal of Economic Behavior \& Organization}, 3, 323--343.

\bibitem[\protect\citeauthoryear{Rabin}{Rabin}{2000}]{R2000calibration}
\textsc{Rabin, M.} (2000): \enquote{Risk Aversion and Expected-Utility Theory:
  A Calibration Theorem,} \emph{Econometrica}, 68, 1281--1292.

\bibitem[\protect\citeauthoryear{Rivera~Mora and Strack}{Rivera~Mora and
  Strack}{2025}]{RiveraStrack2025}
\textsc{Rivera~Mora, E. and P.~Strack} (2025): \enquote{Information without
  Rents: Mechanism Design without Expected Utility,} December 30, 2025.

\bibitem[\protect\citeauthoryear{Safra and Segal}{Safra and
  Segal}{1998}]{SafraSegal1998}
\textsc{Safra, Z. and U.~Segal} (1998): \enquote{Constant Risk Aversion,}
  \emph{Journal of Economic Theory}, 83, 19--42.

\bibitem[\protect\citeauthoryear{Salant and Rubinstein}{Salant and
  Rubinstein}{2008}]{SalantRubinstein2008}
\textsc{Salant, Y. and A.~Rubinstein} (2008): \enquote{{$(A,f)$}: Choice with
  Frames,} \emph{The Review of Economic Studies}, 75, 1287--1296.

\bibitem[\protect\citeauthoryear{Schmidt and Zank}{Schmidt and
  Zank}{2008}]{SchmidtZank2008}
\textsc{Schmidt, U. and H.~Zank} (2008): \enquote{Risk Aversion in Cumulative
  Prospect Theory,} \emph{Management Science}, 54, 208--216.

\bibitem[\protect\citeauthoryear{Segal}{Segal}{1990}]{Segal1990}
\textsc{Segal, U.} (1990): \enquote{Two-Stage Lotteries without the Reduction
  Axiom,} \emph{Econometrica}, 58, 349--377.

\bibitem[\protect\citeauthoryear{Segal and Spivak}{Segal and
  Spivak}{1990}]{SegalSpivak1990}
\textsc{Segal, U. and A.~Spivak} (1990): \enquote{First Order versus Second
  Order Risk Aversion,} \emph{Journal of Economic Theory}, 51, 111--125.

\bibitem[\protect\citeauthoryear{Sydnor}{Sydnor}{2010}]{Sydnor2010}
\textsc{Sydnor, J.} (2010): \enquote{(Over)insuring Modest Risks,}
  \emph{American Economic Journal: Applied Economics}, 2, 177--199.

\bibitem[\protect\citeauthoryear{Thaler and Johnson}{Thaler and
  Johnson}{1990}]{ThalerJohnson1990}
\textsc{Thaler, R.~H. and E.~J. Johnson} (1990): \enquote{Gambling with the
  House Money and Trying to Break Even: The Effects of Prior Outcomes on Risky
  Choice,} \emph{Management Science}, 36, 643--660.

\bibitem[\protect\citeauthoryear{Tversky and Kahneman}{Tversky and
  Kahneman}{1992}]{TverskyKahneman1992}
\textsc{Tversky, A. and D.~Kahneman} (1992): \enquote{Advances in Prospect
  Theory: Cumulative Representation of Uncertainty,} \emph{Journal of Risk and
  Uncertainty}, 5, 297--323.

\bibitem[\protect\citeauthoryear{Yaari}{Yaari}{1987}]{yaari1987dual}
\textsc{Yaari, M.~E.} (1987): \enquote{The Dual Theory of Choice under Risk,}
  \emph{Econometrica: Journal of the Econometric Society}, 55, 95--115.

\end{thebibliography}

\end{document}